\documentclass[aps,pra,reprint,floatfix,amsmath,amssymb]{revtex4-2}
\usepackage{graphicx}
\usepackage{bm}
\usepackage{hyperref}
\newcommand{\ket}[1]{|#1\rangle}
\newcommand{\bra}[1]{\langle#1|}
\newcommand{\Tr}{\operatorname{Tr}}
\newcommand{\hb}{h_2}
\usepackage{braket}
\begin{document}
\title{Sending-or-not-sending quantum key distribution: An effective-measurement approach}
\author{Georgi Bebrov}
\affiliation{Technical University of Varna, Bulgaria}
\begin{abstract}
We investigate sending-or-not-sending (SNS) quantum key distribution using an effective-measurement approach. The signal alphabet comprises the vacuum state and two coherent states of opposite phases, with an adjustable phase-selection probability. Using the source-replacement scheme, we express the conditional entropy of Alice's raw bit given Eve's quantum information in terms of the conditional density operator of Alice and Bob. The analysis is conducted in the asymptotic regime under collective attacks and requires neither explicit tagging of the optical states nor single-photon phase-error estimation. We primarily consider key generation from exclusive clicks at the destructive output port, for which the raw bits are equiprobable and error free in the ideal fixed-phase scenario. Numerical results characterize the rate--distance behavior under attenuation, detector inefficiency, dark counts, and residual phase mismatch. Comparisons with the two-port realization, conventional SNS, and phase-matching quantum key distribution illustrate the phase-mismatch tolerance under the specified optical and resource assumptions. Complete characterization of the effective measurement is assumed; a finite-test-state security analysis remains open.
\end{abstract}
\maketitle

\section{Introduction}

Quantum key distribution (QKD) enables two distant parties to establish a shared secret key by exploiting the laws of quantum mechanics \cite{Bennett1984,ekert,b92}. Its practical implementation is limited by optical losses and imperfections of the sources and detectors.
The decoy-state method \cite{hwang,lo2005,wang2005,ma2005} addresses
security issues arising from the use of weak coherent states in place of single-photon states, whereas measurement-device-independent (MDI) QKD \cite{lo2012} eliminates vulnerabilities associated with the
measurement devices.\\
\indent The secret-key capacity of a repeaterless pure-loss optical channel is given by the Pirandola--Laurenza--Ottaviani--Banchi
(PLOB) bound \cite{plob}. Twin-field (TF) QKD, introduced by Lucamarini \textit{et al.} \cite{lucamarini}, overcomes the linear
rate--transmittance scaling by exploiting optical interference at an intermediate station. Subsequent developments include phase-matching (PM) QKD \cite{ma2018}, sending-or-not-sending (SNS) QKD \cite{wang}, and related TF-QKD protocols and security analyses \cite{curty2019,cui2019,lin}. \\
\indent Unlike PM-QKD, SNS-QKD encodes a raw bit in the sending decision rather than the optical phase. Since only one party sends a nonvacuum state in a correct SNS raw-key configuration, the corresponding detection probabilities are insensitive to the relative optical phase. Extensions of SNS-QKD include practical decoy-state implementations \cite{yu2019}, discrete phase randomization \cite{jiang}, and two-way
classical postprocessing \cite{xu2020}. Experimental demonstrations have established its potential for long-distance quantum communications
\cite{liu2019,chen2021,liu2023}.\\
\indent Conventional SNS security analyses estimate the contribution of untagged single-photon events and their phase-error probability. Despite the phase insensitivity of correct raw-key detection events, residual phase mismatch may degrade the estimated single-photon
privacy contribution. It is therefore of interest to investigate SNS encoding within a security framework that does not require explicit phase-error estimation. \\
\indent General approaches to QKD security analysis determine the secret-key rate from the quantum states compatible with the observed statistics \cite{dw,coles2016,winick2018}. In particular, Lin and L\"utkenhaus \cite{lin} formulate the security analysis of PM-MDI QKD in terms of an effective measurement. Its characterization enables evaluation of Eve's Holevo information without an explicit separation of tagged
and untagged events.\\
\indent Here we investigate SNS-QKD within this effective-measurement framework. The signal alphabet consists of the vacuum and two coherent states whose optical phases differ by $\pi$. Since the raw bit depends solely on the sending decision, the phase-selection probability provides an additional degree of freedom. Fixed-phase encoding and uniform binary phase randomization are accommodated within the same framework.\\
\indent Using source replacement, we derive the conditional density operator of Alice's and Bob's auxiliary systems. The conditional entropy of
the raw bit given Eve's quantum information is then expressed directly in terms of this density operator, taking into account the entire accepted ensemble, including erroneous events. The analysis is asymptotic and assumes collective attacks.\\
\indent The principal realization accepts only exclusive clicks at the destructive output port. We also consider the two-port realization and evaluate the rate--distance functions for different residual phase mismatches. Comparisons with conventional SNS and PM-QKD are made
under a common optical model and specified resource assumptions. The numerical analysis assumes complete characterization of the effective measurement.\\
\indent The remainder of this paper is organized as follows. Section~\ref{proposed-protocol} describes the proposed protocol, including the
binary phase randomization and the underlying assumptions. Section~\ref{sec-analysis} presents the security analysis based on the source-replacement scheme and effective-measurement characterization, leading to the asymptotic secret-key-rate expression. Section~\ref{results} presents the numerical results and
comparisons with conventional SNS-QKD and PM-QKD.
Section~\ref{conclusion} concludes the paper. Detailed mathematical derivations are provided in the Appendices.

\section{Proposed protocol}
\label{proposed-protocol}
Alice and Bob transmit optical states to an untrusted intermediate
station, Charlie. Following Ref.~\cite{lin}, we distinguish between
states used for key generation and parameter estimation. Unlike
PM-QKD, the raw bit is encoded in the sending decision.\\
\indent The protocol is characterized by the following steps:

\begin{enumerate}
\item \textit{Mode selection.}
In each round, Alice and Bob independently choose the key-generation
mode with probability $p_Z$ or the test (parameter estimation) mode with probability $1-p_Z$.
Their respective choices are denoted by $m_A,m_B\in\{0,1\}$, where
$0$ corresponds to key generation and $1$ to parameter estimation. 
\item \textit{State preparation.}
In the key-generation mode, each party independently prepares a coherent state of mean photon number $\mu$ with probability $\epsilon$
or a vacuum state with probability $1-\epsilon$. Conditioned on sending, Alice (Bob) selects a phase $\phi_A$ ($\phi_B$) from $\{0,\pi\}$ with probabilities $1-q$ and $q$, respectively. The signal alphabet is
\begin{equation}
		\mathcal{A}=
		\left\{
		\ket{0},\ket{\alpha},\ket{-\alpha}
		\right\},
		\label{signal_alphabet}
	\end{equation}
where $\alpha=\sqrt{\mu}$. We denote its elements by
\begin{equation}
		\ket{\psi_i}=\ket{\alpha_i},\qquad i\in\{0,1,2\},
	\end{equation}
where
\begin{equation}
		(\alpha_0,\alpha_1,\alpha_2)
		=
		(0,\sqrt{\mu},-\sqrt{\mu}).
	\end{equation}
The corresponding preparation probabilities are
\begin{equation}
		(p_0,p_1,p_2)
		=
		(1-\epsilon,\epsilon(1-q),\epsilon q).
		\label{prob}
	\end{equation}
\indent We optimize the sending probability $\epsilon$ and phase-selection probability $q$ over $0<\epsilon\leq1/2$ and $0\leq q\leq1/2$.
The restriction on $q$ entails no loss of generality in the symmetric optical model, owing to its invariance under simultaneous inversion of the sending phases.\\
\indent In the test mode, Alice (Bob) independently selects an intensity $\mu_A$ ($\mu_B$) and a phase $\theta_A$ ($\theta_B$), with $\theta_A,\theta_B\in[0,2\pi)$. The test states are
\begin{equation}
		\ket{\sqrt{\mu_A}e^{i\theta_A}},
		\qquad
		\ket{\sqrt{\mu_B}e^{i\theta_B}}.
		\label{test_states}
	\end{equation}
Irrespective of their mode choices, Alice and Bob transmit their prepared states to Charlie.
\item \textit{Measurement.}
In an honest realization, Charlie combines the received fields at a balanced beam splitter followed by threshold detectors $D_+$ and $D_-$. The publicly announced measurement outcome is
\begin{equation}
		\kappa\in\Omega=\{+,-,?,d\},
	\end{equation}
with the following detection patterns:
\begin{equation}
		\begin{array}{c|cc}
			\kappa & D_+ & D_-\\ \hline
			+ & \text{click} & \text{no click}\\
			- & \text{no click} & \text{click}\\
			? & \text{no click} & \text{no click}\\
			d & \text{click} & \text{click}
		\end{array}
		\label{measurement_outcomes}
	\end{equation}
We primarily consider key generation from the outcome $\kappa=-$. The destructive port suppresses simultaneous sending events for fixed-phase encoding and perfect phase matching. Both exclusive-click outcomes can also be employed for key generation; all four outcomes
are used in parameter estimation.\\
\indent The above steps are repeated a sufficiently large number of times. After Charlie announces the outcomes, Alice and Bob perform the following classical operations over an authenticated public channel.
\item \textit{Sifting.}
Alice and Bob disclose $m_A$ and $m_B$. The key-generation set $\mathcal K_-$ comprises the rounds satisfying
\begin{equation}
 m_A=m_B=0,\qquad \kappa=-.
 \label{sifting_condition}
\end{equation}
All other signal-round outcomes are excluded from key generation. Rounds satisfying $m_A=m_B=1$ are assigned to the parameter-estimation set irrespective of $\kappa$, while mismatched-mode rounds are discarded. The sending decisions and optical phases of retained key-generation rounds remain private, except for rounds sacrificed for parameter estimation.
\item \textit{Parameter estimation.}
For each test round, Alice and Bob disclose the intensities $\mu_A,\mu_B$ and phases $\theta_A,\theta_B$. Together with Charlie's announcements, these data yield the conditional probabilities
\begin{equation}
		P(\kappa|\mu_A,\theta_A,\mu_B,\theta_B)
	\end{equation}
for all $\kappa\in\Omega$. Unlike conventional decoy-state methods, which infer photon-number yields from phase-randomized states, the present approach uses coherent probes of specified complex amplitudes to constrain the effective measurement operators \cite{lin}. The bit-error probability $E_-$ is evaluated from the characterized measurement or estimated from a random sample of retained rounds. The protocol is aborted if a positive secret-key fraction cannot be certified.
\item \textit{Key map.}
Alice assigns $0$ to the vacuum and $1$ to either coherent sending state, whereas Bob employs the complementary assignment. Given the states $\ket{\psi_i}$ and $\ket{\psi_j}$, their raw-bit values are
\begin{equation}
		a(i)=
		\begin{cases}
			0, & i=0,\\
			1, & i\in\{1,2\},
		\end{cases}
		\label{alice_key_map}
	\end{equation}
and
\begin{equation}
		b(j)=
		\begin{cases}
			1, & j=0,\\
			0, & j\in\{1,2\}.
		\end{cases}
		\label{bob_key_map}
	\end{equation}
Thus sending--not-sending (SN) and not-sending--sending (NS) configurations yield equal bits, whereas sending--sending (SS) and not-sending--not-sending (NN) configurations yield erroneous bits
(Table~\ref{key_mapping}).
\begin{table}[htbp]
		\centering
		\caption{Raw-key assignments associated with the
			sending-or-not-sending decisions of Alice and Bob.}
		\label{key_mapping}
		\begin{tabular}{c|cc|cc|c}
			\hline\hline
			Configuration & Alice & Bob & $a$ & $b$ & Event\\
			\hline
			NN & N & N & 0 & 1 & Erroneous\\
			NS & N & S & 0 & 0 & Correct\\
			SN & S & N & 1 & 1 & Correct\\
			SS & S & S & 1 & 0 & Erroneous\\
			\hline\hline
		\end{tabular}
	\end{table}
The key assignment depends neither on the optical phase nor on the conclusive outcome. Unlike PM-QKD, no announcement-dependent bit inversion is required.
\item \textit{Error correction and privacy amplification.}
Alice and Bob perform one-way error correction (from Alice to Bob) on $\mathcal K_-$, followed by verification and privacy amplification.
The extractable key length is determined by the conditional entropy and error-correction leakage for the outcome $\kappa=-$. No key is extracted from constructive-port rounds in this realization.
\end{enumerate}

\subsection{Binary phase randomization}

Conditioned on sending, the state averaged over the private phase choice is
\begin{equation}
	\rho_S(q)
	=
	(1-q)\ket{\alpha}\bra{\alpha}
	+
	q\ket{-\alpha}\bra{-\alpha}.
	\label{sending_state}
\end{equation}
Expanding the coherent states in the Fock basis yields
\begin{equation}
	\begin{split}
		\rho_S(q)
		&=
		e^{-\mu}
		\sum_{n,m=0}^{\infty}
		\frac{\alpha^n(\alpha^*)^m}{\sqrt{n!m!}}\\
		&\quad\times
		[1-q+q(-1)^{n+m}]
		\ket{n}\bra{m}.
	\end{split}
	\label{sending_state_fock}
\end{equation}
Since $(-1)^{n+m}$ depends on the parity of $n+m$, the corresponding matrix elements are
\begin{equation}
	\begin{split}
		\bra{n}\rho_S(q)\ket{m}
		&=
		\frac{e^{-\mu}\alpha^n(\alpha^*)^m}
		{\sqrt{n!m!}}\times
		\begin{cases}
			1, & n+m\text{ is even},\\
			1-2q, & n+m\text{ is odd}.
		\end{cases}
	\end{split}
	\label{fock_elements}
\end{equation}
\indent For $q=0$, the sending state is the pure state $\ket{\alpha}$ (fixed-phase encoding). For $q=1/2$, the two phases are equiprobable (uniform binary phase randomization), and the coherences between
Fock states of opposite parity vanish, whereas those within either parity subspace are preserved. For intermediate $q$, the former coherences are reduced by the factor $1-2q$.\\
\indent The phase-selection probability also affects interference in the SS configuration. Given independent phase choices, the probabilities of identical and opposite phases are, respectively,
\begin{equation}
	P_{\rm same}=(1-q)^2+q^2,
\end{equation}
and
\begin{equation}
	P_{\rm opposite}=2q(1-q).
\end{equation}
Opposite-phase sending states can give rise to destructive-port clicks even when the channels are perfectly phase matched. Thus varying $q$ affects both Eve's information and the bit-error probability. We optimize $q$ together with $\epsilon$ and $\mu$.

\subsection{Assumptions and remarks}

Alice's and Bob's state-preparation devices are trusted and fully characterized; the channels and Charlie's measurement apparatus are under Eve's control. We assume independent rounds and no additional leakage of preparation choices. A common optical phase convention is required for signal and test states. Any reference signals and associated information accessible to Eve must be included in the source model.\\
\indent Following Ref.~\cite{lin}, we initially consider coherent test amplitudes covering the complex plane. In the asymptotic limit, the observed statistics determine the relevant effective-POVM matrix elements in principle. For a finite test-state alphabet, one must instead bound the rate over compatible effective
measurements.\\
\indent In the asymptotic regime, $p_Z$ can approach unity while the number of test rounds tends to infinity. Thus the sifting factor $p_Z^2$ can approach unity.

\section{Security analysis}
\label{sec-analysis}
Following Lin and L\"utkenhaus \cite{lin}, we derive the asymptotic secret-key rate under collective attacks by combining source replacement with effective-measurement characterization.

\subsection{Source-replacement scheme}

In the equivalent entanglement-based representation, Alice prepares the bipartite state
\begin{equation}
	\ket{\Phi}^{AA'}
	=
	\sum_{i=0}^{2}\sqrt{p_i}\ket{i}^{A}\ket{\psi_i}^{A'},
	\label{source_alice}
\end{equation}
where $\{\ket{0},\ket{1},\ket{2}\}$ is an orthonormal basis of the three-dimensional Hilbert space $\mathcal H_A$, and
\begin{equation}
	\ket{\psi_0}=\ket{0},\quad
	\ket{\psi_1}=\ket{\alpha},\quad
	\ket{\psi_2}=\ket{-\alpha}.
\end{equation}
with preparation probabilities [Eq.~\eqref{prob}]
\begin{equation}
	p_0=1-\epsilon,\quad
	p_1=\epsilon(1-q),\quad
	p_2=\epsilon q.
\end{equation}
Bob similarly prepares
\begin{equation}
	\ket{\Phi}^{BB'}
	=
	\sum_{j=0}^{2}\sqrt{p_j}\ket{j}^{B}\ket{\psi_j}^{B'}.
	\label{source_bob}
\end{equation}
Alice and Bob retain $A$ and $B$, respectively, and transmit the optical systems $A'$ and $B'$ to Charlie. A measurement of $A$ in the basis $\{\ket i\}$ prepares $\ket{\psi_i}$ in $A'$ with probability $p_i$; an analogous result holds for Bob. Hence this representation is equivalent to the prepare-and-measure protocol.\\
\indent Since the local measurements commute with operations on the optical systems, they may be postponed virtually until after Charlie's announcement. The independently prepared joint state is
\begin{equation}
	\begin{split}
		\ket{\Phi}^{ABA'B'}
		&=
		\ket{\Phi}^{AA'}\otimes\ket{\Phi}^{BB'}\\
		&=
		\sum_{i,j=0}^{2}\sqrt{p_ip_j}
		\ket{ij}^{AB}\ket{\Psi_{ij}}^{A'B'},
	\end{split}
	\label{joint_source}
\end{equation}
where
\begin{equation}
	\ket{\Psi_{ij}}^{A'B'}
	=
	\ket{\psi_i}^{A'}\otimes\ket{\psi_j}^{B'}.
\end{equation}

\subsection{Measurement channel}

We describe the optical transmission and Charlie's measurement jointly by a quantum channel
\begin{equation}
	\mathcal{E}:
	\mathcal{L}(\mathcal{H}_{A'}\otimes\mathcal{H}_{B'})
	\longrightarrow
	\mathcal{L}(\mathcal{H}_C),
\end{equation}
where $C$ is the classical announcement register. Let
$\{F^\kappa\}_{\kappa\in\Omega}$ be the positive operator-valued measure (POVM) describing the effective measurement, with outcomes defined in Eq.~\eqref{measurement_outcomes}. For an arbitrary
optical input state $\rho^{A'B'}$,
\begin{equation}
	\mathcal{E}(\rho^{A'B'})
	=
	\sum_{\kappa\in\Omega}
	\Tr_{A'B'}(F^\kappa\rho^{A'B'})
	\ket{\kappa}\bra{\kappa}^{C},
	\label{measurement_channel}
\end{equation}
where
\begin{equation}
	F^\kappa\succeq 0,\qquad
	\sum_{\kappa\in\Omega}F^\kappa=I^{A'B'}.
\end{equation}
\indent In the source-replacement representation, $A$ and $B$ are unaffected by the measurement channel. Extending $\mathcal E$ by the identity channel $\mathcal I^{AB}$ gives
\begin{equation}
	\begin{split}
		\rho^{ABC}
		&=
		(\mathcal{I}^{AB}\otimes\mathcal{E})
		(\rho^{ABA'B'})\\
		&=
		\sum_{\kappa\in\Omega}
		\Tr_{A'B'}\left[
		(I^{AB}\otimes F^\kappa)
		\rho^{ABA'B'}
		\right]\\
		&\quad\otimes
		\ket{\kappa}\bra{\kappa}^{C}.
	\end{split}
	\label{joint_measurement_channel}
\end{equation}
\indent The untrusted channel encompasses optical propagation, Charlie's measurement, and any operations performed by Eve on the optical systems. The equivalence of Eq.~\eqref{measurement_channel} and the representation of Lin and L\"utkenhaus \cite{lin} for evaluating Eve's Holevo information is established in Appendix~\ref{appendix_LL}.\\
\indent To account for Eve's quantum information, we introduce an isometric extension of $\mathcal E$,
\begin{equation}
	U:\mathcal{H}_{A'}\otimes\mathcal{H}_{B'}
	\longrightarrow
	\mathcal{H}_C\otimes\mathcal{H}_E,
\end{equation}
such that
\begin{equation}
	U^\dagger U=I^{A'B'}
\end{equation}
and
\begin{equation}
	\mathcal{E}(\rho^{A'B'})
	=
	\Tr_E(U\rho^{A'B'}U^\dagger).
\end{equation}
Eve is granted access to the full environment $E$.
The corresponding transformation of the composite system is
\begin{equation}
	\begin{split}
		\rho^{ABCE}
		&=
		(I^{AB}\otimes U)
		\rho^{ABA'B'}\\
		&\quad\times
		(I^{AB}\otimes U^\dagger),
	\end{split}
	\label{joint_isometric_extension}
\end{equation}
Tracing out $E$ yields
\begin{equation}
	\rho^{ABC}=\Tr_E(\rho^{ABCE}).
\end{equation}
as in Eq.~\eqref{joint_measurement_channel}.\\
\indent For a joint optical signal $\ket{\Psi_{ij}}^{A'B'}$, the isometry
takes the form
\begin{equation}
	U\ket{\Psi_{ij}}^{A'B'}
	=
	\sum_{\kappa\in\Omega}
	\ket{\kappa}^{C}\otimes
	\ket{e_{ij}^\kappa}^{E},
	\label{isometry}
\end{equation}
where $\ket{e_{ij}^\kappa}^E$ is Eve's subnormalized conditional state for the input $(i,j)$ and announcement $\kappa$. Introducing the measurement operators
\begin{equation}
	K^\kappa:
	\mathcal{H}_{A'}\otimes\mathcal{H}_{B'}
	\longrightarrow
	\mathcal{H}_E,
\end{equation}
defined by
\begin{equation}
	K^\kappa=(\bra{\kappa}^{C}\otimes I^E)U,
\end{equation}
we obtain
\begin{equation}
	\ket{e_{ij}^\kappa}^{E}
	=
	K^\kappa\ket{\Psi_{ij}}^{A'B'},
\end{equation}
The corresponding effective POVM elements satisfy
\begin{equation}
	F^\kappa=(K^\kappa)^\dagger K^\kappa.
\end{equation}
Thus the conditional announcement probability is
\begin{equation}
	\begin{split}
		P(\kappa|i,j)
		&=
		\braket{e_{ij}^\kappa|e_{ij}^\kappa}\\
		&=
		\bra{\Psi_{ij}}
		(K^\kappa)^\dagger K^\kappa
		\ket{\Psi_{ij}}\\
		&=
		\bra{\Psi_{ij}}F^\kappa\ket{\Psi_{ij}}.
	\end{split}
	\label{conditional_probability}
\end{equation}
and the overlaps between Eve's subnormalized states are
\begin{equation}
	\begin{split}
		\braket{e_{ij}^\kappa|e_{kl}^\kappa}
		&=
		\bra{\Psi_{ij}}
		(K^\kappa)^\dagger K^\kappa
		\ket{\Psi_{kl}}\\
		&=
		\bra{\Psi_{ij}}F^\kappa\ket{\Psi_{kl}}.
	\end{split}
	\label{overlap}
\end{equation}
Equation~\eqref{overlap} relates the distinguishability of Eve's conditional states to the effective POVM matrix elements.

\subsection{Conditional joint quantum state}

Applying $U$ to the optical systems in Eq.~\eqref{joint_source} gives
\begin{equation}
	\begin{split}
		\ket{\Phi}^{ABCE}
		&=
		(I^{AB}\otimes U)\ket{\Phi}^{ABA'B'}\\
		&=
		\sum_{\kappa\in\Omega}
		\sum_{i,j=0}^{2}\sqrt{p_ip_j}
		\ket{ij}^{AB}\ket{\kappa}^{C}
		\ket{e_{ij}^\kappa}^{E}.
	\end{split}
	\label{joint_state}
\end{equation}
The joint state remains pure. Projection of the register $C$ onto $\ket{\kappa}$ yields the subnormalized joint state
\begin{equation}
	\begin{split}
		\ket{\widetilde{\Phi}^\kappa}^{ABE}
		&=
		(I^{AB}\otimes\bra{\kappa}^{C}
		\otimes I^E)\ket{\Phi}^{ABCE}\\
		&=
		(I^{AB}\otimes K^\kappa)
		\ket{\Phi}^{ABA'B'}\\
		&=
		\sum_{i,j=0}^{2}\sqrt{p_ip_j}
		\ket{ij}^{AB}\ket{e_{ij}^\kappa}^{E},
	\end{split}
	\label{unnormalized_conditional_joint_state}
\end{equation}
whose squared norm is the announcement probability
\begin{equation}
	\begin{split}
		P_\kappa
		&=
		\braket{\widetilde{\Phi}^\kappa|
			\widetilde{\Phi}^\kappa}\\
		&=
		\sum_{i,j=0}^{2}p_ip_j
		\braket{e_{ij}^\kappa|e_{ij}^\kappa}\\
		&=
		\sum_{i,j=0}^{2}p_ip_jP(\kappa|i,j).
	\end{split}
	\label{announcement_probability}
\end{equation}
Provided $P_\kappa>0$, normalization gives
\begin{equation}
	\begin{split}
		\ket{\Phi^\kappa}^{ABE}
		&=
		\frac{\ket{\widetilde{\Phi}^\kappa}^{ABE}}
		{\sqrt{P_\kappa}}\\
		&=
		\frac{(I^{AB}\otimes K^\kappa)
			\ket{\Phi}^{ABA'B'}}
		{\sqrt{P_\kappa}}\\
		&=
		\frac{1}{\sqrt{P_\kappa}}
		\sum_{i,j=0}^{2}\sqrt{p_ip_j}
		\ket{ij}^{AB}\ket{e_{ij}^\kappa}^{E}.
	\end{split}
	\label{conditional_joint_state}
\end{equation}
\indent Tracing out $E$, we obtain
\begin{equation}
	\rho_{AB}^\kappa
	=
	\Tr_E\left(
	\ket{\Phi^\kappa}\bra{\Phi^\kappa}^{ABE}
	\right).
\end{equation}
Substituting Eq.~\eqref{conditional_joint_state} yields
\begin{equation}
	\begin{split}
		\rho_{AB}^\kappa
		&=
		\frac{1}{P_\kappa}
		\sum_{i,j,k,l=0}^{2}
		\sqrt{p_ip_jp_kp_l}\\
		&\quad\times
		\braket{e_{kl}^\kappa|e_{ij}^\kappa}
		\ket{ij}\bra{kl}^{AB}.
	\end{split}
\end{equation}
Using Eq.~\eqref{overlap}, we find
\begin{equation}
	\begin{split}
		\rho_{AB}^\kappa
		&=
		\frac{1}{P_\kappa}
		\sum_{i,j,k,l=0}^{2}
		\sqrt{p_ip_jp_kp_l}\\
		&\quad\times
		\bra{\Psi_{kl}}F^\kappa\ket{\Psi_{ij}}
		\ket{ij}\bra{kl}^{AB}.
	\end{split}
	\label{conditional_AB}
\end{equation}
Alternatively, Eq.~\eqref{joint_measurement_channel} gives
\begin{equation}
	\rho_{AB}^\kappa
	=
	\frac{1}{P_\kappa}
	\Tr_{A'B'}\left[
	(I^{AB}\otimes F^\kappa)
	\rho^{ABA'B'}
	\right].
	\label{conditional_AB_direct}
\end{equation}
with
\begin{equation}
	\begin{split}
		P_\kappa
		&=
		\Tr_{ABA'B'}\left[
		(I^{AB}\otimes F^\kappa)
		\rho^{ABA'B'}
		\right]\\
		&=
		\Tr_{A'B'}\left(
		F^\kappa\rho^{A'B'}
		\right),
	\end{split}
\end{equation}
where $\rho^{A'B'}=\Tr_{AB}(\rho^{ABA'B'})$.\\
\indent Thus $\rho_{AB}^\kappa$ is determined by the preparation probabilities and effective POVM matrix elements between the joint signal states. Although the optical Hilbert spaces are infinite dimensional, $\dim(\mathcal H_A\otimes\mathcal H_B)=9$.\\
\indent Eve's reduced density operator is
\begin{equation}
	\begin{split}
		\rho_E^\kappa
		&=
		\Tr_{AB}\left(
		\ket{\Phi^\kappa}\bra{\Phi^\kappa}^{ABE}
		\right)\\
		&=
		\frac{1}{P_\kappa}
		\sum_{i,j=0}^{2}p_ip_j
		\ket{e_{ij}^\kappa}\bra{e_{ij}^\kappa}^{E}.
	\end{split}
	\label{conditional_E}
\end{equation}
Since $\ket{\Phi^\kappa}^{ABE}$ is pure, its Schmidt decomposition across $AB|E$ implies that $\rho_{AB}^\kappa$ and $\rho_E^\kappa$
share the same nonzero spectrum, including multiplicities. Hence
\begin{equation}
	S(\rho_E^\kappa)=S(\rho_{AB}^\kappa),
	\label{entropy_equivalence}
\end{equation}
where $S(\rho)=-\Tr(\rho\log_2\rho)$ is the von Neumann entropy. Eve's entropy can therefore be evaluated by diagonalizing the nine-dimensional density operator $\rho_{AB}^\kappa$, without explicitly constructing her states.

\subsection{Key-generation measurements}

Although $A$ and $B$ are three-dimensional, the raw-key alphabet is binary. Alice's projective measurement is specified by
\begin{equation}
	\begin{split}
		M_0^A&=\ket{0}\bra{0}^{A},\\
		M_1^A&=\ket{1}\bra{1}^{A}+\ket{2}\bra{2}^{A}.
	\end{split}
	\label{alice_measurement}
\end{equation}
and Bob's complementary assignment by
\begin{equation}
	\begin{split}
		M_0^B&=\ket{1}\bra{1}^{B}+\ket{2}\bra{2}^{B},\\
		M_1^B&=\ket{0}\bra{0}^{B}.
	\end{split}
	\label{bob_measurement}
\end{equation}
These coarse-grained projectors associate both sending states with the same raw-bit value. The joint probability of the two
outcomes, conditioned on $\kappa$, is
\begin{equation}
	P(a,b|\kappa)
	=
	\Tr\left[
	(M_a^A\otimes M_b^B)\rho_{AB}^\kappa
	\right].
	\label{joint_key_distribution}
\end{equation}
The corresponding bit-error probability is
\begin{equation}
	\begin{split}
		E_\kappa
		&=
		P(0,1|\kappa)+P(1,0|\kappa)\\
		&=
		\Tr\left[
		(M_0^A\otimes M_1^B+
		M_1^A\otimes M_0^B)\rho_{AB}^\kappa
		\right].
	\end{split}
	\label{bit_error}
\end{equation}
Thus accepted SS and NN events contribute to the bit-error probability, whereas accepted SN and NS events yield equal bits.

\subsection{Conditional entropy and Holevo information}

Let $K_A$ denote the classical register containing Alice's raw bit. After her key-generation measurement, the classical--quantum state
of $K_AE$ is
\begin{equation}
	\rho_{K_AE}^\kappa
	=
	\sum_{a=0}^{1}w_a^\kappa
	\ket{a}\bra{a}^{K_A}\otimes\rho_{E|a}^\kappa,
	\label{cq_state}
\end{equation}
where
\begin{equation}
	w_a^\kappa
	=
	\Tr\left[
	(M_a^A\otimes I^B)\rho_{AB}^\kappa
	\right]
	\label{bit_probability}
\end{equation}
is the probability of Alice obtaining $a$ conditioned on $\kappa$. For $w_a^\kappa>0$, Eve's corresponding conditional state is
\begin{equation}
	\begin{split}
		\rho_{E|a}^\kappa
		&=
		\frac{1}{w_a^\kappa P_\kappa}
		\sum_{\substack{i,j\\a(i)=a}}
		p_ip_j
		\ket{e_{ij}^\kappa}\bra{e_{ij}^\kappa},
	\end{split}
	\label{eve_conditional}
\end{equation}
with $a(i)$ given by Alice's key map. Tracing out $K_A$ yields
\begin{equation}
	\rho_E^\kappa
	=
	\sum_{a=0}^{1}w_a^\kappa\rho_{E|a}^\kappa.
\end{equation}
The Holevo information is
\begin{equation}
	\chi(K_A:E|\kappa)
	=
	S(\rho_E^\kappa)
	-
	\sum_{a=0}^{1}w_a^\kappa S(\rho_{E|a}^\kappa).
	\label{holevo}
\end{equation}
\indent We now express this quantity in terms of density operators on $AB$. Define the normalized projected density operator
\begin{equation}
	\rho_{AB|a}^\kappa
	=
	\frac{
		(M_a^A\otimes I^B)\rho_{AB}^\kappa
		(M_a^A\otimes I^B)
	}{w_a^\kappa}.
	\label{projected_AB}
\end{equation}
Since the normalized projection of $\ket{\Phi^\kappa}^{ABE}$ onto Alice's raw-bit subspace is pure,
\begin{equation}
	S(\rho_{E|a}^\kappa)
	=
	S(\rho_{AB|a}^\kappa).
\end{equation}
Using Eq.~\eqref{entropy_equivalence} in Eq.~\eqref{holevo} gives
\begin{equation}
		\chi(K_A:E|\kappa)
		=
		S(\rho_{AB}^\kappa)
		-
		\sum_{a=0}^{1}w_a^\kappa S(\rho_{AB|a}^\kappa).
	\label{holevo_AB}
\end{equation}
The conditional entropy of Alice's raw bit is therefore
\begin{equation}
	\begin{split}
		H(K_A|E,\kappa)
		&=
		H(K_A|\kappa)-\chi(K_A:E|\kappa)\\
		&=
		\hb(w_0^\kappa)-\chi(K_A:E|\kappa),
	\end{split}
	\label{conditional_entropy}
\end{equation}
where $\hb(x)=-x\log_2x-(1-x)\log_2(1-x)$ is the binary Shannon entropy. In general, $w_0^\kappa\ne1/2$, so that
$H(K_A|\kappa)$ cannot be replaced by unity. Zero-probability outcomes contribute zero.\\
\indent For a compact representation, we introduce the
dephasing (pinching) channel associated with
Alice's projective measurement,
\begin{equation}
	\mathcal{Z}(\rho)
	=
	\sum_{a=0}^{1}
	(M_a^A\otimes I^B)\rho(M_a^A\otimes I^B),
	\label{pinching_channel}
\end{equation}
which removes coherence between distinct raw-bit
subspaces while preserving coherence within
each subspace.\\
\indent Making use of the conditional density operators
$\rho_{AB|a}^\kappa$, the dephased state can be
expressed as
\begin{equation}
	\mathcal{Z}(\rho_{AB}^\kappa)
	=
	\sum_{a=0}^{1}w_a^\kappa
	\rho_{AB|a}^\kappa.
\end{equation}
Since the conditional density operators $\rho_{AB|0}^\kappa$ and $\rho_{AB|1}^\kappa$ have mutually orthogonal supports, the entropy of their mixture satisfies
\begin{equation}
	\begin{split}
		S(\mathcal{Z}(\rho_{AB}^\kappa))
		&=
		\hb(w_0^\kappa)\\
		&\quad+
		\sum_{a=0}^{1}w_a^\kappa
		S(\rho_{AB|a}^\kappa).
	\end{split}
\end{equation}
\indent Combining Eqs.~\eqref{holevo_AB} and \eqref{conditional_entropy} with the above identity gives
\begin{equation}
		H(K_A|E,\kappa)
		=
		S(\mathcal{Z}(\rho_{AB}^\kappa))
		-
		S(\rho_{AB}^\kappa).
	\label{entropy}
\end{equation}
The evaluation of this expression, including the ideal fixed-phase scenario, is detailed in Appendix~\ref{appendix_conditional_entropies}.\\
\indent Equivalently, one can express the conditional entropy as the quantum relative entropy
\begin{equation}
	H(K_A|E,\kappa)
	=
	D\left(
	\rho_{AB}^\kappa
	\middle\|
	\mathcal{Z}(\rho_{AB}^\kappa)
	\right),
	\label{relative_entropy}
\end{equation}
where
\begin{equation}
	D(\rho\|\sigma)
	=
	\Tr[\rho(\log_2\rho-\log_2\sigma)].
\end{equation}
Indeed, the logarithm of the dephased state is block diagonal, so its trace against $\rho_{AB}^\kappa$ equals its trace against $\mathcal Z(\rho_{AB}^\kappa)$ (on the support of the latter). This formulation incorporates the actual raw-bit distribution and all accepted SS and NN events.

\subsection{Parameter estimation via coherent-state measurement tomography}

The evaluation of Eq.~\eqref{conditional_AB} requires both diagonal and off-diagonal matrix elements of $F^\kappa$ between the joint signal states. Signal-round statistics provide the diagonal elements but do not, in general, determine the off-diagonal elements. Since
the measurement is untrusted, the latter cannot be inferred merely from the nominal optical model.\\
\indent The lack of continuous phase randomization preserves off-diagonal Fock-basis elements of the sending state [Eq.~\eqref{fock_elements}]. Consequently, a conventional decoy-state analysis based on a
photon-number-channel representation cannot be applied directly. Instead, following Ref.~\cite{lin}, we use coherent test states to characterize the effective POVM itself.\\
\indent Given the test states $\ket z$ and $\ket w$, the conditional announcement probability is
\begin{equation}
	Q^\kappa(z,w)
	=
	\bra{z,w}F^\kappa\ket{z,w}.
	\label{test_statistics}
\end{equation}
Expanding the coherent states in the Fock basis yields
\begin{equation}
	\begin{split}
		&e^{|z|^2+|w|^2}Q^\kappa(z,w)\\
		&\quad=
		\sum_{n,m,r,s=0}^{\infty}
		\frac{(z^*)^n(w^*)^m z^r w^s}
		{\sqrt{n!m!r!s!}}
		\bra{n,m}F^\kappa\ket{r,s}.
	\end{split}
	\label{coherent_expansion}
\end{equation}
The coefficients of this real-analytic expansion determine both the diagonal and off-diagonal Fock-basis matrix elements of $F^\kappa$ when $Q^\kappa(z,w)$ is known for all complex amplitudes. Thus the matrix elements
\begin{equation}
	\bra{\Psi_{kl}}F^\kappa\ket{\Psi_{ij}},
\end{equation}
required for Eq.~\eqref{conditional_AB} can be determined in this
ideal tomography limit.\\
\indent For $\mu>0$, the nine joint signal states span a nine-dimensional optical subspace. However, a finite family of coherent probes outside this subspace does not automatically determine the compression of the effective POVM to it.\\
\indent Let $\mathcal S$ denote the set of effective POVMs compatible with the observed statistics. Its elements satisfy
\begin{equation}
	\begin{split}
		F^\kappa&\succeq0,\\
		\sum_{\kappa\in\Omega}F^\kappa&=I,\\
		\bra{z,w}F^\kappa\ket{z,w}
		&=Q^\kappa(z,w),
	\end{split}
	\label{feasible_set}
\end{equation}
for all employed test-state combinations, together with the signal-round constraints. Minimizing Eq.~\eqref{entropy} over $\mathcal S$ yields a conservative lower bound on the conditional entropy. A rigorous finite-dimensional formulation must account
for the test-state components outside the signal subspace or use an equivalent representation of their constraints.\\
\indent The numerical analysis below assumes complete characterization of the relevant effective-POVM matrix elements. The finite-test-state problem remains outside the scope of the present work.

\subsection{Secret-key rate}

According to the Devetak--Winter bound \cite{dw}, the asymptotic secret-key fraction associated with outcome $\kappa$ is
\begin{equation}
	r_\kappa
	=
	H(K_A|E,\kappa)-H(K_A|K_B,\kappa),
	\label{dw_fraction}
\end{equation}
where $K_B$ denotes Bob's raw-bit register. Fano's inequality gives
\begin{equation}
	H(K_A|K_B,\kappa)\leq\hb(E_\kappa).
\end{equation}
Taking into account the error-correction inefficiency $f_{\rm EC}\geq1$ and the probability $p_Z^2P_-$ of satisfying the sifting condition [Eq.~\eqref{sifting_condition}], the achievable secret-key rate per emitted round for the destructive-port-only protocol is
\begin{equation}
 R=p_Z^2 P_-\times\max\{0,H(K_A|E,-)-f_{\rm EC}\hb(E_-)\}.
 \label{rate}
\end{equation}
Invoking Eq.~\eqref{entropy}, we obtain
\begin{align}
 R&=p_Z^2 P_-\times\max\big\{0,S(\mathcal Z(\rho_{AB}^-))\nonumber\\
 &\quad-S(\rho_{AB}^-)-f_{\rm EC}\hb(E_-)\big\}.
 \label{rate_explicit}
\end{align}
The rate is zero if $P_-=0$. Although the conditional-state analysis applies to all announcements, only $\kappa=-$ enters this expression. For incomplete parameter estimation, the entropy must be minimized
over $\mathcal S$ subject to the observed announcement and error statistics. Equation~\eqref{rate_explicit} is evaluated in the ideal tomography limit and does not constitute a finite-key guarantee.

\section{Key-rate evaluation and results}
\label{results}

\subsection{Optical model}

Let $L$ be the total Alice--Bob distance and $\alpha_f$ the fiber attenuation coefficient in dB/km. For symmetric channels, the transmissivity of either arm is
\begin{equation}
	t=10^{-\alpha_f L/20}.
\end{equation}
Detector inefficiency is incorporated into the effective arm transmissivity $\tau=\eta_dt$.\\
\indent The optical model includes attenuation, detector inefficiency, dark counts, and a constant residual phase mismatch $\delta$. The effective POVM matrix elements are derived in Appendix~\ref{appendix_optical}. In particular, Eqs.~\eqref{compact_minus} and \eqref{conditional_AB} determine $\rho_{AB}^-$, which enters Eq.~\eqref{rate_explicit}. The optical model provides the numerical statistics and does not constitute a trust assumption in the security analysis.

\subsection{Conventional SNS benchmark}

We use the asymptotic SNS model \cite{wang} with ideal decoy-state estimates and both exclusive-click outcomes. Its rate per signal-window pair is
\begin{equation}
 R_{\rm SNS}=[2\epsilon(1-\epsilon)\mu e^{-\mu}Y_1(1-\hb(e_1^{\rm ph}))-f_{\rm EC}Q_Z\hb(E_Z)]_+.
\end{equation}
where $[y]_+=\max\{0,y\}$. The gains conditioned on zero, one, and two sending users are, respectively,
\begin{align}
 Q_{00}&=2p_d(1-p_d),\\
 Q_{01}&=2(1-p_d)e^{-x/2}[1-(1-p_d)e^{-x/2}],\\
 Q_{11}&=2(1-p_d)e^{-x}I_0(x)-2(1-p_d)^2e^{-2x},
\end{align}
where $x=\tau\mu$ and $I_0$ is the modified Bessel function arising from uniform relative-phase averaging. The erroneous gain is $Q_e=(1-\epsilon)^2Q_{00}+\epsilon^2Q_{11}$, and the
total gain is $Q_Z=Q_e+2\epsilon(1-\epsilon)Q_{01}$, giving $E_Z=Q_e/Q_Z$. The single-photon yield and phase-error probability are modeled as
\begin{align}
 Y_1&=\tau(1-p_d)+(1-\tau)Q_{00},\\
 e_1^{\rm ph}&=\frac{\tau(1-p_d)\sin^2(\delta/2)+(1-\tau)Q_{00}/2}{Y_1}.
\end{align}
The mismatch is deliberately left uncompensated in both schemes. This ideal-decoy benchmark neglects phase-sifting and test overhead and is not a simulation of a particular experimental SNS implementation.

\subsection{Numerical results}

\begin{figure*}[p]
	\centering
	\includegraphics[width=.50\textwidth]{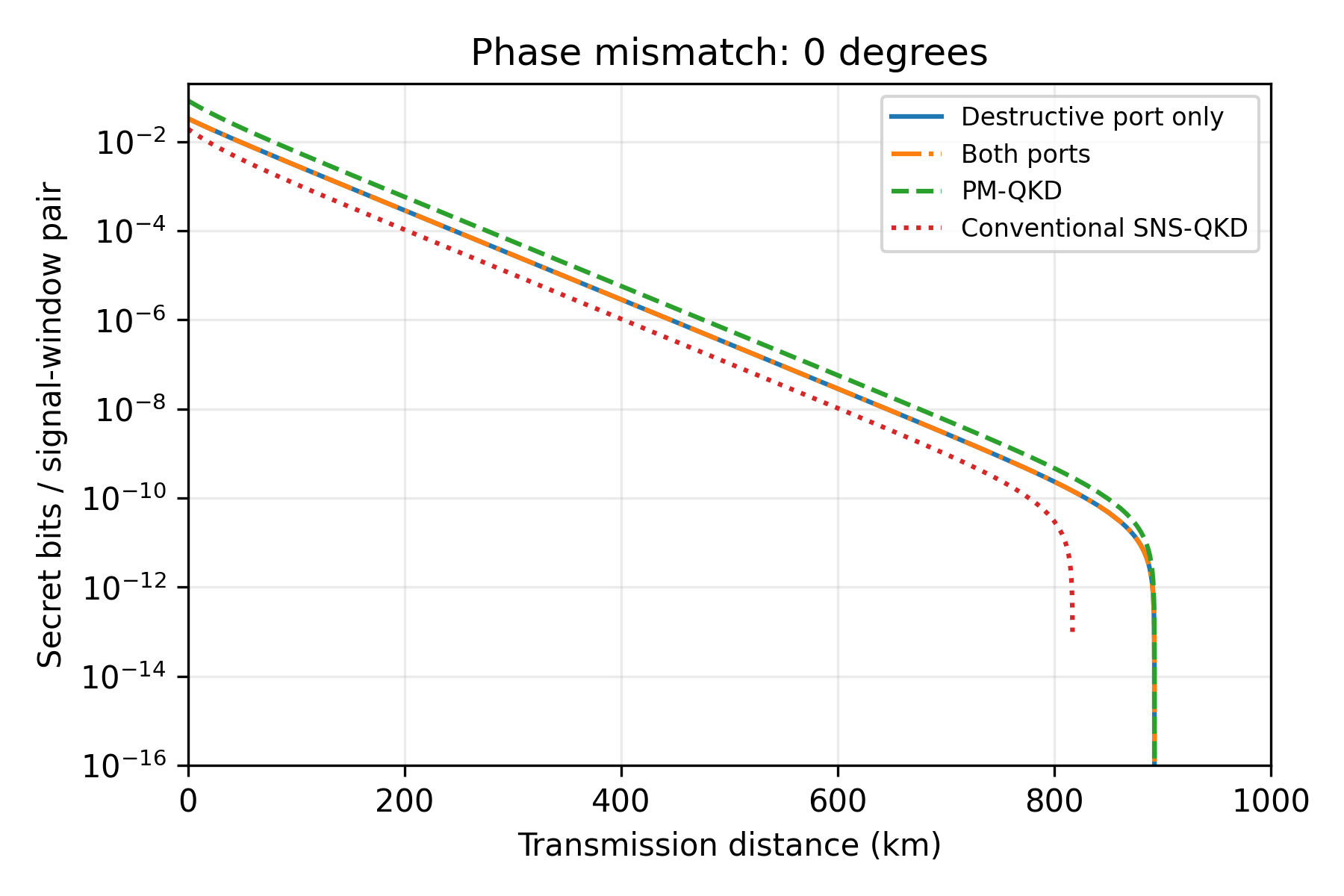}\includegraphics[width=.50\textwidth]{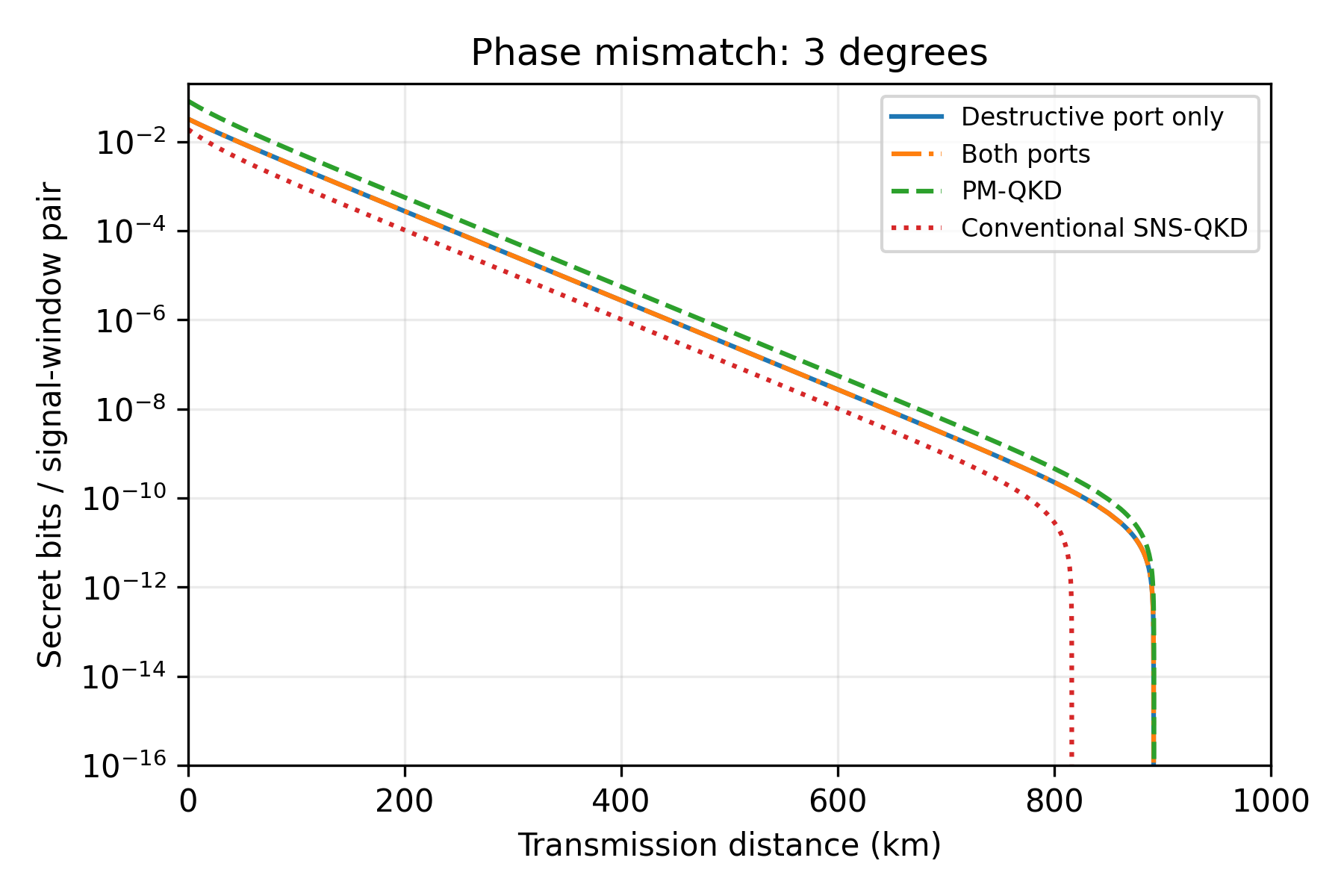}\\
	\includegraphics[width=.50\textwidth]{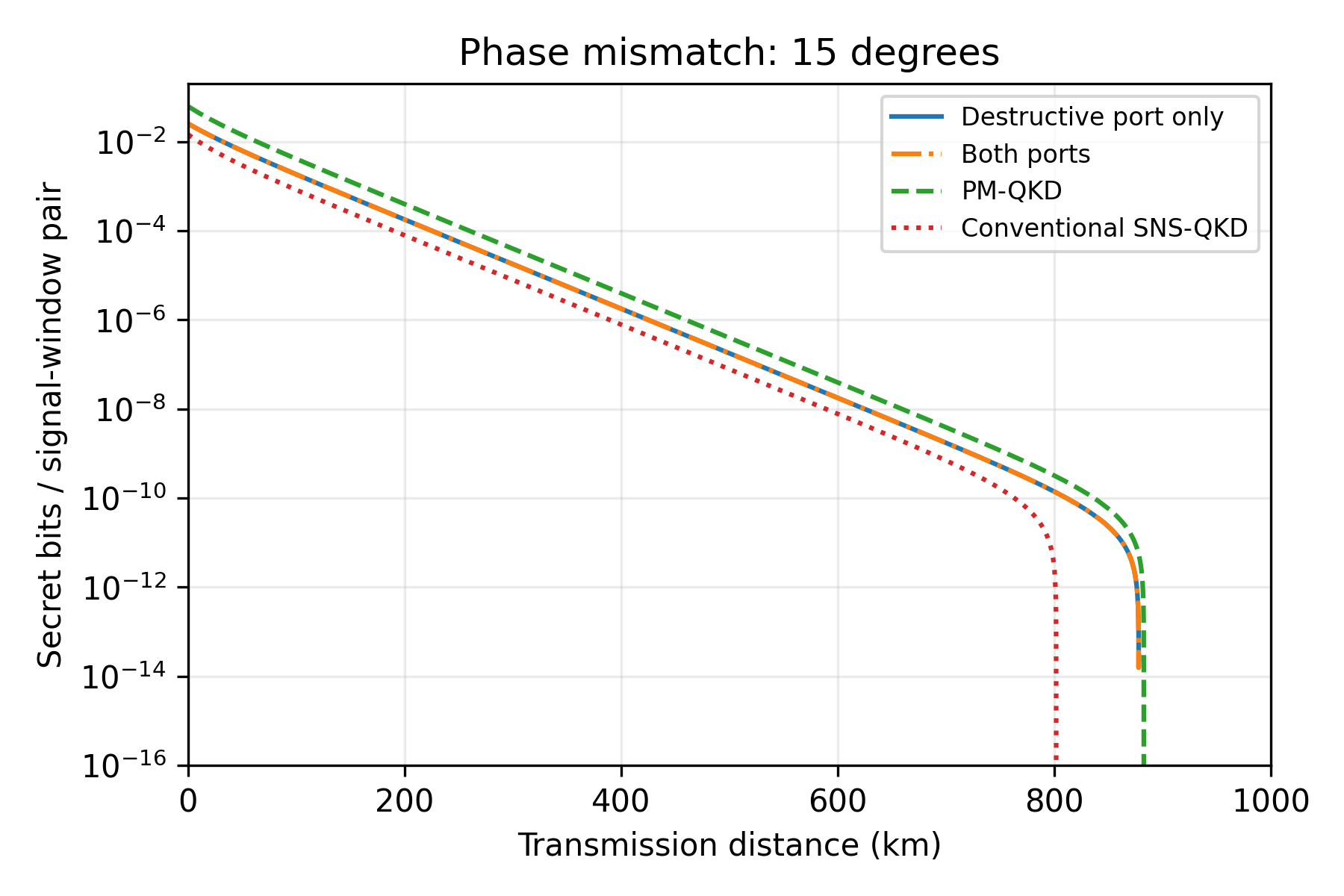}\includegraphics[width=.50\textwidth]{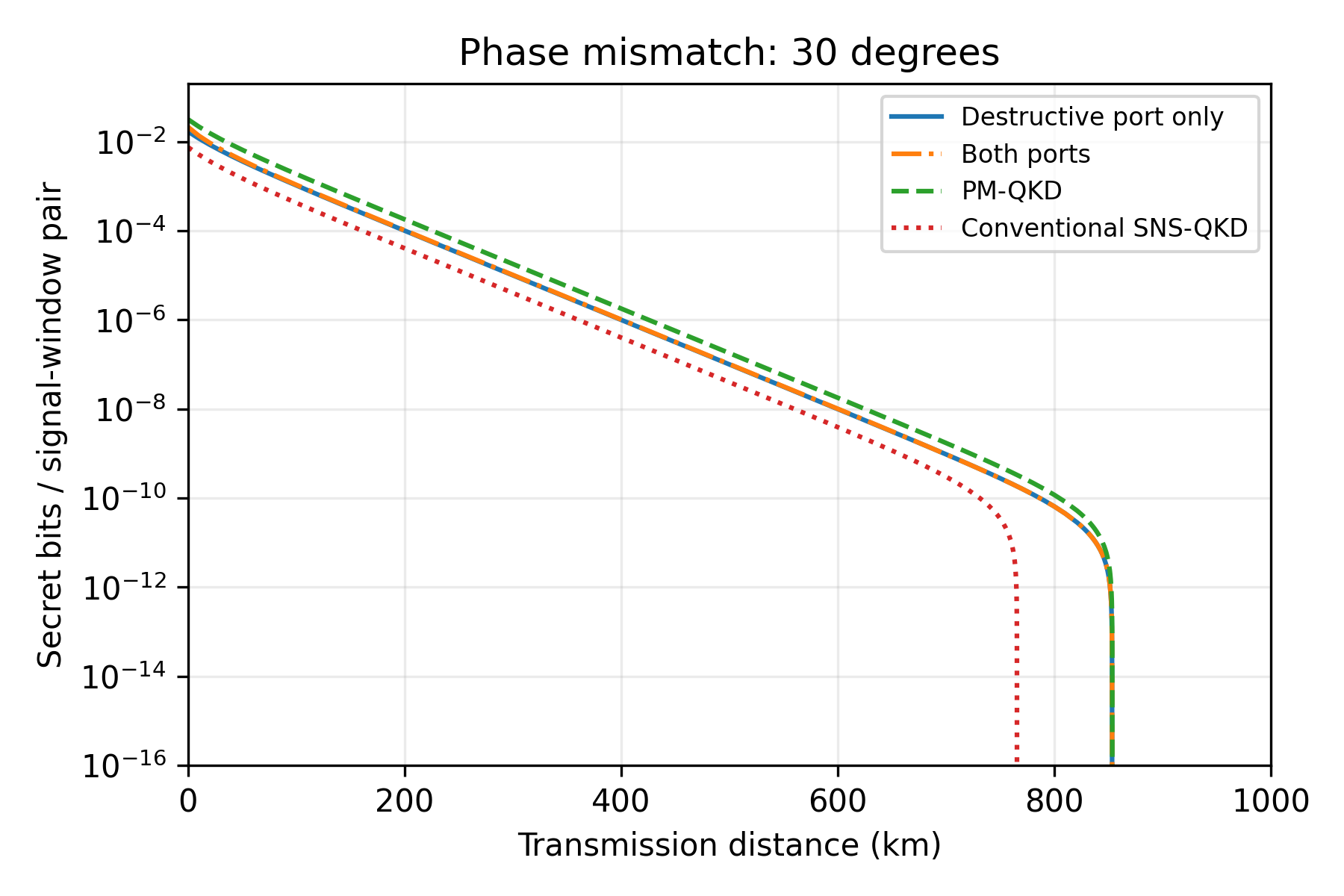}
	\caption{Optimized rate--distance curves for the proposed destructive-port-only protocol (\textit{Destructive port only}), together with the available conventional SNS-QKD and PM-QKD benchmarks. The two-port variant (\textit{Both ports}) is also shown. Zero secret-key rates are omitted.}
	\label{fig:rates}
\end{figure*}

\begin{figure*}[p]
	\centering
	\includegraphics[width=.50\textwidth]{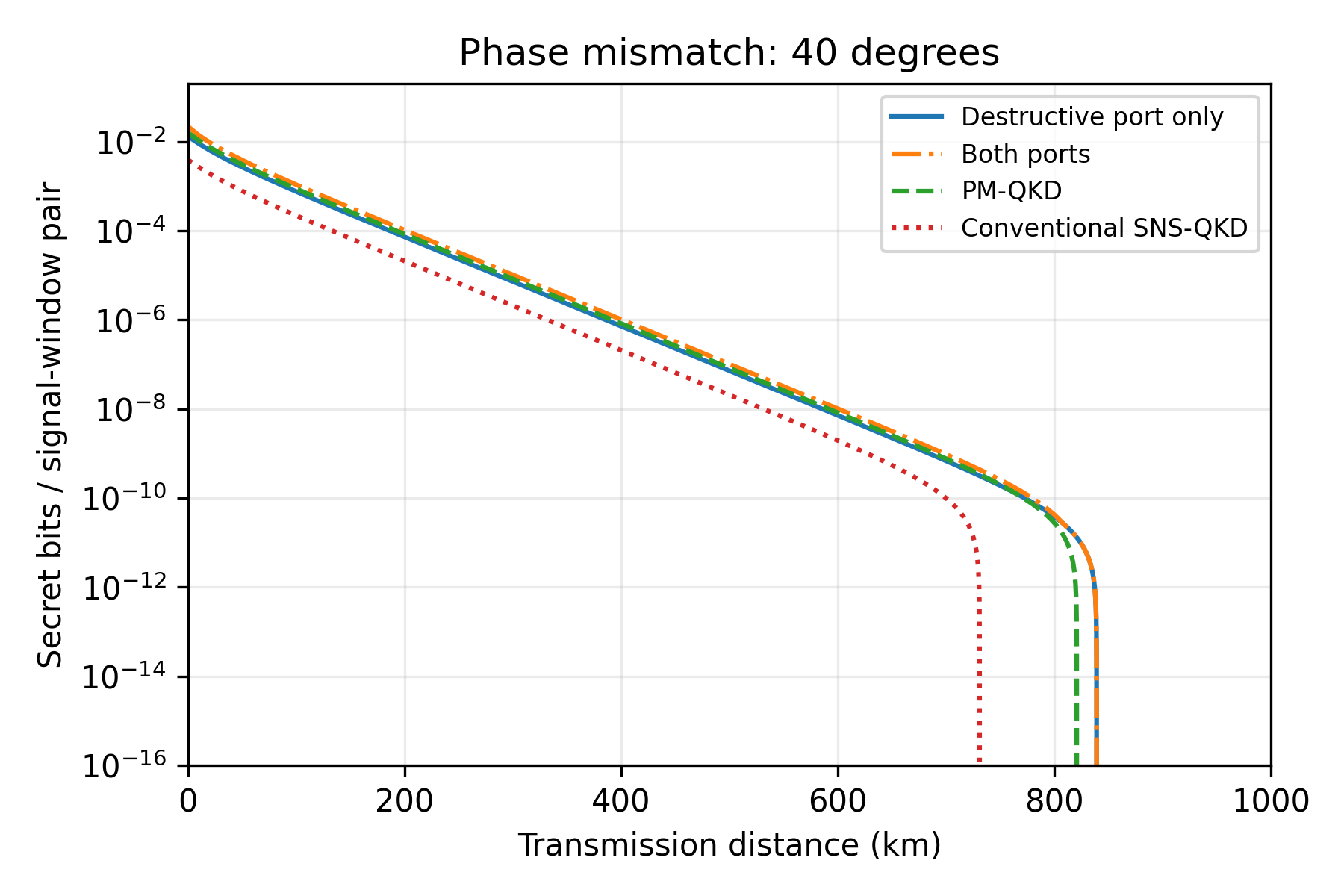}\includegraphics[width=.50\textwidth]{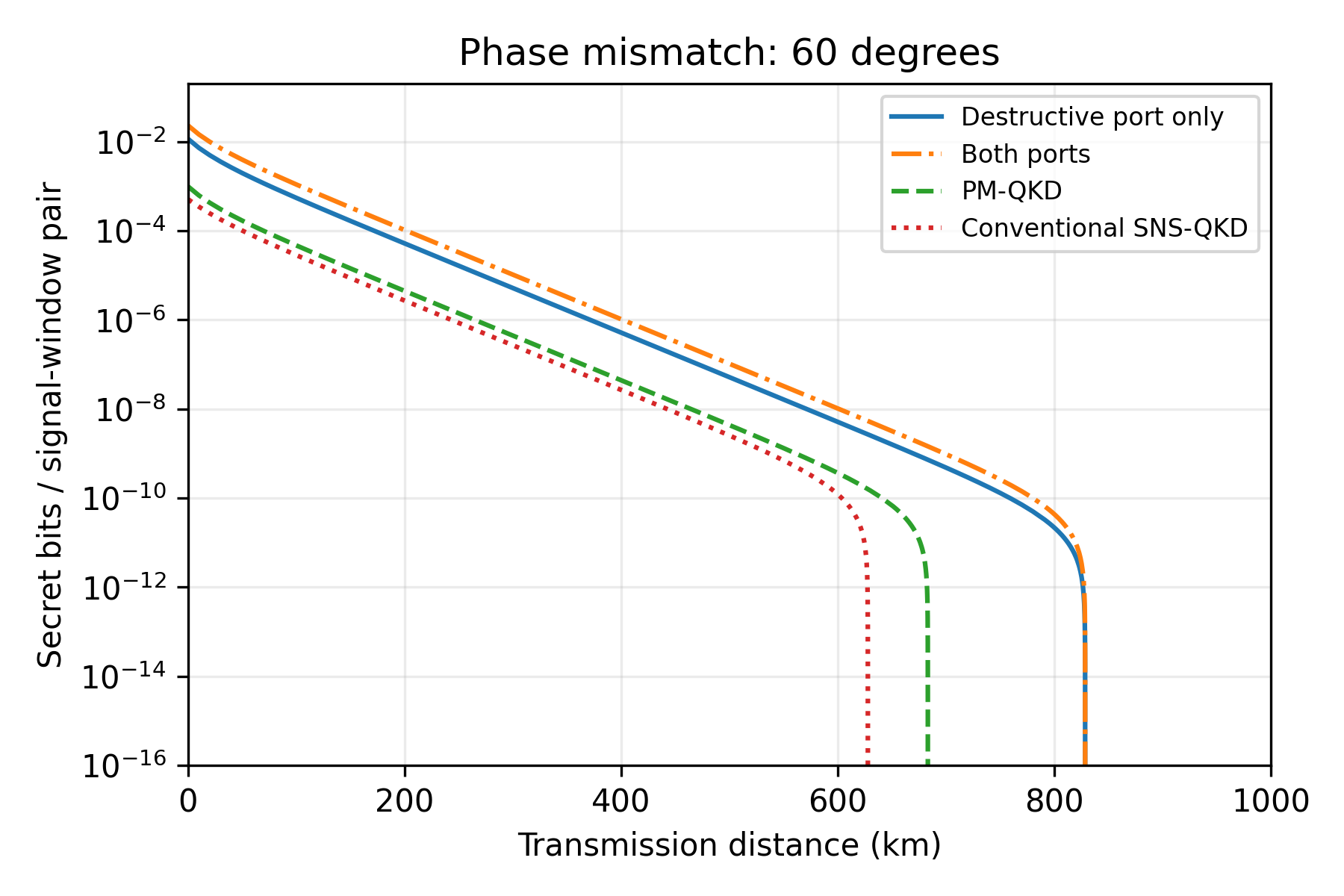}
	\caption{Rate--distance comparisons at larger residual phase mismatches.}
	\label{fig:rates_high}
\end{figure*}

\begin{figure}[t]
\centering\includegraphics[width=\columnwidth]{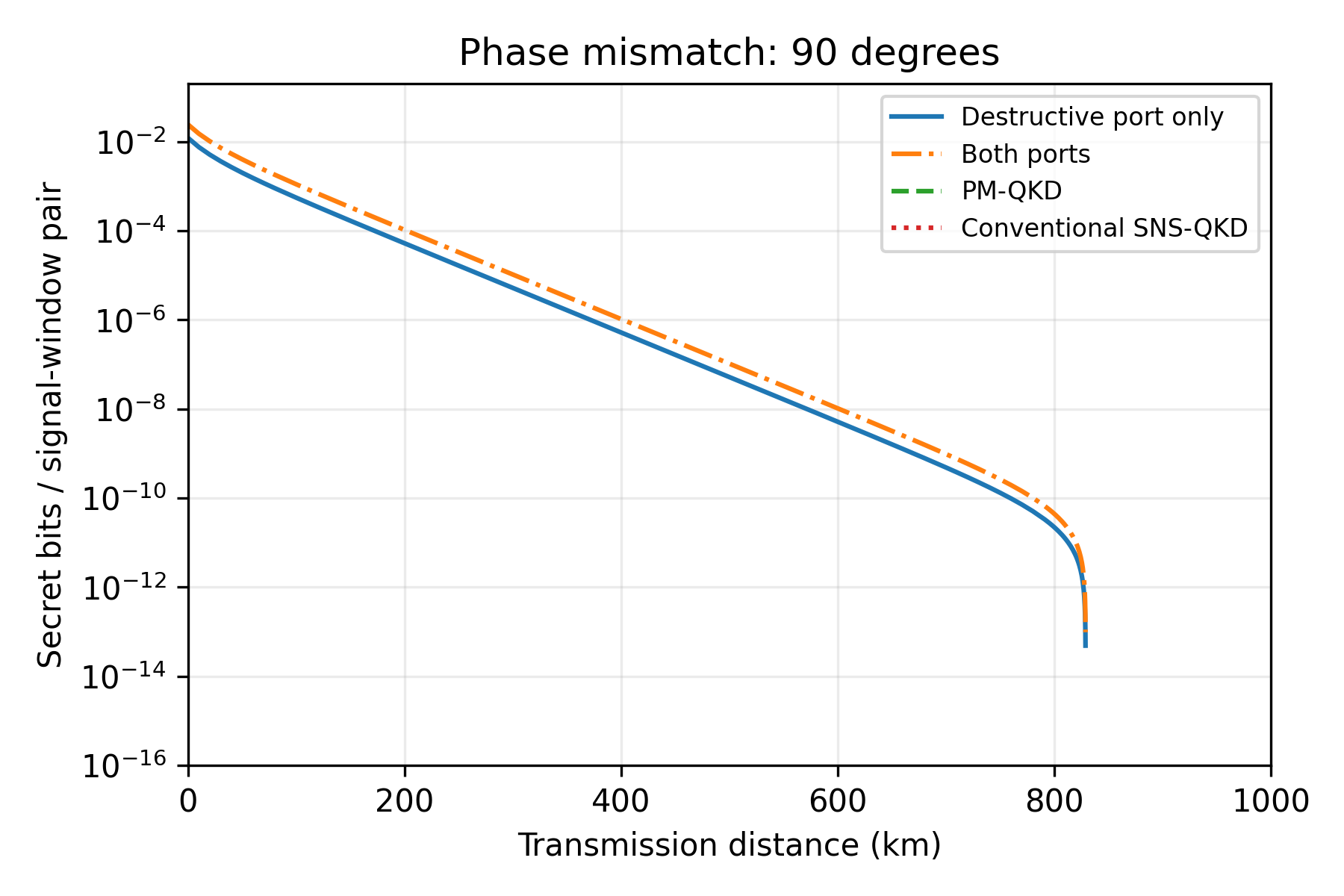}
\caption{Rate--distance comparison at a residual mismatch of $90^\circ$. The PM benchmark yields no positive rate on the investigated grid.}
\label{fig:rates_90}
\end{figure}

We use $\alpha_f=0.2$ dB/km, $\eta_d=0.8$,
$p_d=10^{-11}$, and $f_{\rm EC}=1.1$.
The secret-key rates are expressed in secret bits
per signal-window pair, i.e., omitting the sifting
factor $p_Z^2$. No active odd-parity pairing is applied.\\
\indent For each realization of the proposed protocol,
the source parameters are independently optimized
for each transmission distance and residual phase
mismatch over the intervals
$10^{-4}\leq\mu\leq2$,
$10^{-4}\leq\epsilon\leq0.5$, and $0\leq q\leq0.5$ using multistart bounded L-BFGS-B optimization \cite{byrd1995,ugray2007}.
The initial candidates are drawn from
$\mu\in\{0.05,0.15,0.45,0.9\}$,
$\epsilon\in\{0.02,0.08,0.2,0.4,0.5\}$, and
$q\in\{0,0.15,0.5\}$. The two best initial candidates are refined for the unrestricted optimization problem and for each fixed endpoint of $q$, namely, $q=0$ and $q=0.5$. The candidate yielding the highest secret-key rate is retained. For the two-port realization, the
optimal parameters obtained for the destructive-port-only
realization are also included among the candidates.
This numerical procedure does not guarantee
global optimality.\\
\indent In the two-port realization, the raw-key sequences associated with the two exclusive-click announcements are processed independently. The resulting secret-key rate is
\begin{equation}
	R_{\rm both}=R_-+R_+,
\end{equation}
where each contribution is bounded from below by zero.
Consequently, for identical source parameters,
$R_{\rm both}\geq R_-$.\\
\indent Figures~\ref{fig:rates}, \ref{fig:rates_high},
and \ref{fig:rates_90} depict the optimized
rate--distance functions for the two realizations
of the proposed protocol, together with the
available conventional SNS-QKD and PM-QKD benchmarks.
Figure~\ref{fig:rates} corresponds to residual phase
mismatches of $0^\circ$, $3^\circ$, $15^\circ$,
and $30^\circ$, whereas Figs.~\ref{fig:rates_high}
and \ref{fig:rates_90} illustrate the performance
at larger residual phase mismatches.\\
\indent To quantify the relative performance of the proposed protocol, Table~\ref{tab:rates} presents the ratios $R_-/R_{\rm both}$ and $R_-/R_{\rm PM}$ at a
representative transmission distance of $600$ km,
together with the optimized phase-selection
probability $q_-$ of the destructive-port-only
realization.
\begin{table}[t]
	\caption{Secret-key-rate ratios and optimized
		phase-selection probability $q_-$ for the
		destructive-port-only realization at $L=600$ km.
		The dash indicates an undefined ratio owing
		to a vanishing PM-QKD rate.}
	\label{tab:rates}
	\begin{ruledtabular}
		\begin{tabular}{cccc}
			$\delta$ & $R_-/R_{\rm both}$
			& $R_-/R_{\rm PM}$ & $q_-$\\
			\hline
			$0^\circ$  & 1.000 & 0.500  & 0.00000\\
			$3^\circ$  & 1.000 & 0.491  & 0.00000\\
			$15^\circ$ & 1.000 & 0.450  & 0.00002\\
			$30^\circ$ & 0.982 & 0.558  & 0.00116\\
			$40^\circ$ & 0.706 & 0.873  & 0.00703\\
			$60^\circ$ & 0.500 & 14.030 & 0.50000\\
			$90^\circ$ & 0.500 & ---    & 0.50000\\
		\end{tabular}
	\end{ruledtabular}
\end{table}
\indent As shown in Table~\ref{tab:rates}, restricting
key generation to the destructive output port
does not reduce the numerically optimized
secret-key rate at $L=600$ km for the three
smallest phase mismatches considered. At $\delta=30^\circ$ and $\delta=40^\circ$,
the destructive-port-only realization retains
approximately $98\%$ and $71\%$ of the two-port
rate, respectively. In this regime, the optimized phase-selection probability remains close to zero, indicating that nearly fixed-phase encoding is favored.\\
\indent At $\delta=60^\circ$ and $\delta=90^\circ$,
the optimization selects uniform binary phase randomization ($q_-=1/2$). Under these conditions, the symmetry between the two output ports is restored, and the destructive-port-only realization achieves
one half of the two-port rate.\\
\indent The comparison with PM-QKD reveals a different
behavior. Although PM-QKD achieves higher rates
at small residual phase mismatches, its rate
decreases more rapidly as the mismatch increases.
At $\delta=60^\circ$, the destructive-port-only
realization achieves a secret-key rate approximately
14 times that of the PM-QKD benchmark at
$L=600$ km. Furthermore, at $\delta=90^\circ$, the proposed protocol retains a positive secret-key rate,
whereas the PM-QKD benchmark yields a zero rate.\\
\indent These results demonstrate the phase-mismatch
tolerance of the proposed protocol under the
considered optical model and parameter-estimation
assumptions.

\subsection{Phase-matching benchmark under the same security framework}

For comparison, we consider the PM-MDI-QKD protocol of Lin and L\"utkenhaus \cite{lin}, which employs the equiprobable alphabet $\{\ket{\alpha},\ket{-\alpha}\}$. Its rate is derived within the same effective-measurement framework and optical model in
Appendix~\ref{appendix_PM}.\\
\indent The secret-key rate per signal-window pair is
\begin{equation}
	R_{\rm PM}=(Q_c+Q_e)\times
	\max\left\{0,1-\chi_{\rm PM}
	-f_{\rm EC}\hb(E_{\rm PM})\right\},
\end{equation}
where $Q_c$ and $Q_e$ are the respective correct and erroneous exclusive-click probabilities, and $E_{\rm PM}=Q_e/(Q_c+Q_e)$. The Holevo quantity $\chi_{\rm PM}$ is evaluated from the conditional density operator in Eq.~\eqref{PM_conditional_AB}.\\
\indent The benchmark employs the same $\alpha_f$, $\eta_d$, $p_d$, and $f_{\rm EC}$ as the proposed protocol. For each distance and mismatch, $\mu$ is independently optimized over $10^{-4}\leq\mu\leq2$ by bounded scalar optimization. The comparison therefore uses equivalent optical conditions and rate normalization rather than reproducing the specific
parameters of Ref.~\cite{lin}.

\subsection{Comparison under severe residual phase mismatch}

For $p_d\ll x\ll1$, the mean SS intensity at the destructive port is $x[1-(1-2q)^2\cos\delta]$. The corresponding bit-error probability approaches
\begin{equation}
 E_-\simeq\frac{\epsilon[1-(1-2q)^2\cos\delta]}{1-\epsilon(1-2q)^2\cos\delta}.
\end{equation}
For $q=1/2$, the phase-dependent term vanishes. Uniform
binary phase randomization restores port symmetry in the nominal model but does not restore raw-bit uniformity. For identical remaining parameters, the two-port rate is then twice the destructive-port rate.\\
\indent At $600$ km, the PM benchmark exceeds the destructive-port rate at $40^\circ$, whereas the reverse holds at $60^\circ$. No more precise crossover interval can be inferred from these sampled mismatches. At $90^\circ$, the proposed variant retains a positive rate at $800$ km, while no positive PM rate is found
on the distance grid. For the seven mismatches considered, the largest evaluated distance with a positive rate is the same for the two SNS realizations. These distances are grid points, not exact limiting distances.\\
\indent A known constant phase offset can, in principle, be compensated; the comparison deliberately assumes no compensation. Stochastic phase drift, phase-reference overhead, and finite coherent-probe bounds are not included.

\section{Conclusion}
\label{conclusion}

We have investigated SNS-QKD within an effective-measurement security framework based on
the approach of Lin and L\"utkenhaus. The proposed protocol employs a three-state optical alphabet with an adjustable binary phase-selection probability. Using the source-replacement scheme, we have expressed the conditional entropy of Alice's raw bit given Eve's quantum information directly in terms of the conditional density operator of Alice's and Bob's auxiliary systems.
The resulting asymptotic security analysis under collective attacks accounts for the complete accepted
ensemble without requiring an explicit decomposition
into tagged and untagged events or estimation of
the single-photon phase-error probability.\\
\indent Particular attention has been devoted to the influence of residual phase mismatch on the secret-key rate. Unlike PM-QKD, the proposed protocol encodes information in the sending-or-not-sending decisions rather than in the optical phases. Consequently, the detection probabilities associated with the correct SNS
configurations are insensitive to the relative optical
phase. The effective-measurement approach, in turn, accounts for the entire conditional ensemble without requiring an explicit estimation of the single-photon
phase-error probability.\\
\indent Two realizations of the proposed protocol have been considered, depending on whether one or both output
ports are employed for key generation. The numerical results indicate that restricting key generation to the destructive port incurs little or no rate penalty at small residual phase mismatches, whereas the two-port realization becomes increasingly advantageous at larger mismatches.\\
\indent Comparisons with conventional SNS-QKD and PM-QKD
demonstrate the favorable rate--distance behavior of
the proposed protocol under the considered optical
and parameter-estimation assumptions. In particular, at large residual phase mismatches, the proposed protocol outperforms the PM-QKD benchmark and retains positive secret-key rates even at a phase mismatch of $90^\circ$.\\
\indent The present analysis assumes complete characterization of the relevant effective measurement operators. Further work should address security bounds based on a finite set of coherent test states, finite-key effects, and the resources required for optical phase referencing and practical implementation.

\appendix
\section{Relation to the measurement-channel
representation of Lin and L\"utkenhaus}
\label{appendix_LL}

We establish the equivalence of the two measurement-channel representations for evaluating Eve's Holevo information. In the representation of Lin and L\"utkenhaus \cite{lin}, the channel is
\begin{equation}
	\mathcal{E}_{\rm LL}(\rho)
	=
	\sum_{\kappa\in\Omega}
	\sqrt{F^\kappa}\rho\sqrt{F^\kappa}
	\otimes\ket{\kappa}\bra{\kappa}^{C},
	\label{LL_channel}
\end{equation}
where the first system, $E$, represents Eve's residual quantum system, and $C$ is Charlie's classical announcement register. In the present work, the measurement channel explicitly describes only the announcement:
\begin{equation}
	\mathcal{E}(\rho)
	=
	\sum_{\kappa\in\Omega}
	\Tr(F^\kappa\rho)
	\ket{\kappa}\bra{\kappa}^{C}.
	\label{classical_channel}
\end{equation}
Tracing out system $E$ in Eq.~\eqref{LL_channel} gives
\begin{equation}
	\begin{split}
		\Tr_E[\mathcal{E}_{\rm LL}(\rho)]
		&=
		\sum_{\kappa\in\Omega}
		\Tr\left(\sqrt{F^\kappa}\rho\sqrt{F^\kappa}\right)
		\ket{\kappa}\bra{\kappa}^{C}\\
		&=
		\sum_{\kappa\in\Omega}
		\Tr(F^\kappa\rho)
		\ket{\kappa}\bra{\kappa}^{C}\\
		&=\mathcal{E}(\rho),
	\end{split}
\end{equation}
where the second equality follows from cyclicity of the trace. Thus
\begin{equation}
	\mathcal{E}=\Tr_E\circ\mathcal{E}_{\rm LL}.
	\label{channel_relation}
\end{equation}
\indent Consider an isometric realization of the measurement channel in Eq.~\eqref{classical_channel},
\begin{equation}
	U:\mathcal{H}_{A'B'}
	\longrightarrow
	\mathcal{H}_{E}\otimes\mathcal{H}_{C}
\end{equation}
satisfying
\begin{equation}
	\mathcal{E}(\rho)=\Tr_E(U\rho U^\dagger).
\end{equation}
For an arbitrary joint optical signal state $\ket{\Psi_{ij}}$,
the action of the isometry is
\begin{equation}
	U\ket{\Psi_{ij}}
	=
	\sum_{\kappa\in\Omega}
	\ket{e_{ij}^{\kappa}}^{E}
	\ket{\kappa}^{C},
	\label{isometric_channel_LL}
\end{equation}
where $\ket{e_{ij}^{\kappa}}^E$ is Eve's subnormalized state associated with announcement $\kappa$. Introducing the conditional measurement operators
\begin{equation}
	K^\kappa=
	(I_E\otimes\bra{\kappa}^{C})U,
\end{equation}
we obtain
\begin{equation}
	\ket{e_{ij}^{\kappa}}^{E}
	=
	K^\kappa\ket{\Psi_{ij}},
\end{equation}
where
\begin{equation}
	(K^\kappa)^\dagger K^\kappa=F^\kappa.
\end{equation}
Consequently,
\begin{equation}
	\begin{split}
		\braket{e_{ij}^{\kappa}|e_{kl}^{\kappa}}
		&=
		\bra{\Psi_{ij}}(K^\kappa)^\dagger
		K^\kappa\ket{\Psi_{kl}}\\
		&=
		\bra{\Psi_{ij}}F^\kappa\ket{\Psi_{kl}}.
	\end{split}
	\label{overlap_general_LL}
\end{equation}
In the representation of Lin and L\"utkenhaus, the corresponding states are
\begin{equation}
	\ket{e_{ij,{\rm LL}}^\kappa}
	=
	\sqrt{F^\kappa}\ket{\Psi_{ij}}.
\end{equation}
Their pairwise overlaps satisfy
\begin{equation}
	\begin{split}
		\braket{e_{ij,{\rm LL}}^\kappa|
			e_{kl,{\rm LL}}^\kappa}
		&=
		\bra{\Psi_{ij}}\sqrt{F^\kappa}
		\sqrt{F^\kappa}\ket{\Psi_{kl}}\\
		&=
		\bra{\Psi_{ij}}F^\kappa\ket{\Psi_{kl}}.
	\end{split}
	\label{overlap_LL}
\end{equation}
Comparing Eqs.~\eqref{overlap_general_LL} and \eqref{overlap_LL}, we find
\begin{equation}
	\braket{e_{ij}^{\kappa}|e_{kl}^{\kappa}}
	=
	\braket{e_{ij,{\rm LL}}^\kappa|
		e_{kl,{\rm LL}}^\kappa}.
	\label{overlap_equivalence}
\end{equation}
\indent The relation can also be established directly using the polar decomposition
\begin{equation}
	K^\kappa
	=
	V^\kappa\sqrt{F^\kappa},
\end{equation}
where $V^\kappa$ acts isometrically on the support of $F^\kappa$. Hence
\begin{equation}
	\ket{e_{ij}^{\kappa}}
	=
	V^\kappa\ket{e_{ij,{\rm LL}}^\kappa}.
\end{equation}
For a given announcement, the two conditional ensembles are therefore related by an isometry and have identical overlaps. Since the von Neumann entropy is invariant under isometric transformations, the Holevo quantities obtained from these ensembles coincide.\\
\indent Thus the two channel representations are equivalent for evaluating the secret-key rate given the same effective POVM and signal ensemble, provided Eve has access to the full environment of the measurement channel.

\section{Effective measurement operators in the optical model}
\label{appendix_optical}

We derive the effective-POVM matrix elements for the nominal optical model used in the numerical analysis.\\
\indent Consider the joint optical state $\ket{\Psi_{ij}}=\ket{\alpha_i,\alpha_j}$. Propagation along the lossy channels and subsequent interference at Charlie's balanced beam splitter are represented by the isometric transformation
\begin{equation}
	\ket{\Psi_{ij}}
	\longrightarrow
	\ket{u_{ij}}\ket{v_{ij}}\ket{\ell_{ij}},
	\label{optical_transformation}
\end{equation}
where the coherent-state amplitudes at the constructive and destructive output ports are
\begin{equation}
	\begin{split}
		u_{ij}&=\sqrt{\frac{\tau}{2}}
		(\alpha_i+e^{i\delta}\alpha_j),\\
		v_{ij}&=\sqrt{\frac{\tau}{2}}
		(\alpha_i-e^{i\delta}\alpha_j)
	\end{split}
\end{equation}
and the state of the loss modes is
\begin{equation}
	\ket{\ell_{ij}}=
	\ket{\sqrt{1-\tau}\alpha_i,
		\sqrt{1-\tau}\alpha_j}
\end{equation}
Here $\tau=\eta_dt$ incorporates detector inefficiency and $\delta$ denotes the residual phase mismatch applied to Bob's field.\\
\indent Since Eq.~\eqref{optical_transformation} preserves inner products,
\begin{equation}
	\begin{split}
		C_{ij,kl}
		&\equiv\braket{\Psi_{ij}|\Psi_{kl}}\\
		&=\braket{u_{ij}|u_{kl}}
		\braket{v_{ij}|v_{kl}}
		\braket{\ell_{ij}|\ell_{kl}}.
	\end{split}
	\label{source_overlap}
\end{equation}
Using the coherent-state inner product
\begin{equation}
	\braket{z|z'}=
	\exp\left(
	-\frac{|z|^2+|z'|^2}{2}+z^*z'
	\right),
\end{equation}
we obtain
\begin{equation}
	\begin{split}
		C_{ij,kl}=\exp\bigg[
		&-\frac{|\alpha_i|^2+|\alpha_j|^2
			+|\alpha_k|^2+|\alpha_l|^2}{2}\\
		&+\alpha_i^*\alpha_k+\alpha_j^*\alpha_l
		\bigg].
	\end{split}
	\label{source_overlap_explicit}
\end{equation}
\indent Let $p_d$ be the independent dark-count probability of either threshold detector. With detector inefficiency already incorporated into $\tau$, the no-click and click POVM elements are
\begin{equation}
	\Pi_0=(1-p_d)\ket{0}\bra{0},\qquad
	\Pi_1=I-\Pi_0.
	\label{detector_povm}
\end{equation}
respectively. For two arbitrary coherent states $\ket z$ and $\ket{z'}$, we find
\begin{equation}
	\begin{split}
		\bra{z}\Pi_0\ket{z'}
		&=(1-p_d)\braket{z|0}\braket{0|z'}\\
		&=(1-p_d)
		\exp\left(-\frac{|z|^2+|z'|^2}{2}\right)\\
		&=\braket{z|z'}B(z,z'),
	\end{split}
\end{equation}
where we have introduced the auxiliary function
\begin{equation}
	B(z,z')=(1-p_d)e^{-z^*z'}.
	\label{B_function}
\end{equation}
Since $\Pi_1=I-\Pi_0$, the corresponding click matrix element is
\begin{equation}
	\bra{z}\Pi_1\ket{z'}
	=
	\braket{z|z'}[1-B(z,z')].
\end{equation}
\indent An exclusive click at $D_-$ corresponds to the detector POVM element $\Pi_0\otimes\Pi_1$. Using the optical transformation and taking the identity on the loss modes into account gives
\begin{equation}
	\begin{split}
		\bra{\Psi_{ij}}F^-\ket{\Psi_{kl}}
		&=
		\braket{\ell_{ij}|\ell_{kl}}\\
		&\quad\times
		\bra{u_{ij}}\Pi_0\ket{u_{kl}}\\
		&\quad\times
		\bra{v_{ij}}\Pi_1\ket{v_{kl}}.
	\end{split}
\end{equation}
Substituting the detector matrix elements and using
Eqs.~\eqref{source_overlap} and \eqref{B_function} yields
\begin{equation}
	\begin{split}
		\bra{\Psi_{ij}}F^-\ket{\Psi_{kl}}
		&=
		C_{ij,kl}B(u_{ij},u_{kl})\\
		&\quad\times[1-B(v_{ij},v_{kl})].
	\end{split}
	\label{compact_minus}
\end{equation}
Analogously, for an exclusive click at $D_+$,
\begin{equation}
	\begin{split}
		\bra{\Psi_{ij}}F^+\ket{\Psi_{kl}}
		&=
		C_{ij,kl}B(v_{ij},v_{kl})\\
		&\quad\times[1-B(u_{ij},u_{kl})].
	\end{split}
	\label{compact_plus}
\end{equation}
\indent For completeness, the joint outcomes corresponding to
$\Pi_0\otimes\Pi_0$ and $\Pi_1\otimes\Pi_1$ give
\begin{equation}
	\begin{split}
		\bra{\Psi_{ij}}F^?\ket{\Psi_{kl}}
		&=
		C_{ij,kl}B(u_{ij},u_{kl})B(v_{ij},v_{kl}),
	\end{split}
	\label{compact_no_click}
\end{equation}
and
\begin{equation}
	\begin{split}
		\bra{\Psi_{ij}}F^d\ket{\Psi_{kl}}
		&=
		C_{ij,kl}[1-B(u_{ij},u_{kl})]\\
		&\quad\times[1-B(v_{ij},v_{kl})].
	\end{split}
	\label{compact_double_click}
\end{equation}
respectively. Summing the four contributions verifies
the completeness relation
\begin{equation}
	\sum_{\kappa\in\Omega}
	\bra{\Psi_{ij}}F^\kappa\ket{\Psi_{kl}}
	=
	C_{ij,kl}.
\end{equation}
\indent The diagonal elements determine conditional announcement probabilities, while the off-diagonal elements determine Eve's state overlaps via Eq.~\eqref{overlap}. These expressions describe the nominal measurement used to generate numerical statistics; they do not restrict Eve's operations in the
general security analysis.

\section{Evaluation of the conditional entropies}
\label{appendix_conditional_entropies}

We detail the evaluation of the conditional entropy from the conditional density operator of Alice and Bob.

\subsection{General formulation}

For $P_\kappa>0$, Eq.~\eqref{conditional_AB} gives
\begin{equation}
 \bra{ij}\rho_{AB}^\kappa\ket{kl}=
 \frac{\sqrt{p_ip_jp_kp_l}}{P_\kappa}
 \bra{\Psi_{kl}}F^\kappa\ket{\Psi_{ij}}.
\end{equation}
In the basis ordered as $(00,01,02,10,11,12,20,21,22)$,
the density operator has the matrix form
\begin{equation}
 \rho_{AB}^\kappa=\begin{pmatrix}A^\kappa&B^\kappa\\(B^\kappa)^\dagger&C^\kappa\end{pmatrix},
\end{equation}
where $A^\kappa$ and $C^\kappa$ are the $3\times3$ and
$6\times6$ principal blocks corresponding to Alice's raw-bit values $0$ and $1$, respectively. Applying the dephasing channel [Eq.~\eqref{pinching_channel}] yields
\begin{equation}
 \mathcal Z(\rho_{AB}^\kappa)=\begin{pmatrix}A^\kappa&0\\0&C^\kappa\end{pmatrix}.
\end{equation}
\indent Let $\{\lambda_i^\kappa\}_{i=1}^{9}$ be the eigenvalues of $\rho_{AB}^\kappa$, and let $\{a_i^\kappa\}_{i=1}^{3}$ and $\{b_j^\kappa\}_{j=1}^{6}$ be those of $A^\kappa$ and $C^\kappa$, respectively. By the spectral representation of the von Neumann entropy,
\begin{equation}
	S(\rho_{AB}^\kappa)
	=-\sum_{i=1}^{9}
	\lambda_i^\kappa\log_2\lambda_i^\kappa,
\end{equation}
and, owing to the block-diagonal form of the dephased state,
\begin{align}
	S(\mathcal{Z}(\rho_{AB}^\kappa))
	&=-\sum_{i=1}^{3}
	a_i^\kappa\log_2 a_i^\kappa-\sum_{j=1}^{6}
	b_j^\kappa\log_2 b_j^\kappa.
\end{align}
Substitution into Eq.~\eqref{entropy} gives
\begin{align}
	H(K_A|E,\kappa)
	&=-\sum_{i=1}^{3}
	a_i^\kappa\log_2 a_i^\kappa-\sum_{j=1}^{6}
	b_j^\kappa\log_2 b_j^\kappa\nonumber\\
	&\quad+\sum_{k=1}^{9}
	\lambda_k^\kappa\log_2\lambda_k^\kappa.
	\label{conditional_entropy_numerical}
\end{align}
with the convention $0\log_2 0=0$. Notice that the two principal blocks are not individually normalized. Their traces are the conditional raw-bit probabilities and satisfy
\begin{equation}
	\operatorname{Tr}(A^\kappa)
	+
	\operatorname{Tr}(C^\kappa)
	=1.
\end{equation}

\subsection{Construction of the conditional density matrices}

For the nominal optical model, recall that the signal amplitudes are
\begin{equation}
	\alpha_0=0,\qquad
	\alpha_1=\sqrt{\mu},\qquad
	\alpha_2=-\sqrt{\mu},
\end{equation}
with preparation probabilities
\begin{equation}
	p_0=1-\epsilon,\qquad
	p_1=\epsilon(1-q),\qquad
	p_2=\epsilon q.
\end{equation}
The output amplitudes of the two ports are
\begin{align}
	u_{ij}&=\sqrt{\frac{\tau}{2}}
	(\alpha_i+e^{i\delta}\alpha_j),\\
	v_{ij}&=\sqrt{\frac{\tau}{2}}
	(\alpha_i-e^{i\delta}\alpha_j).
\end{align}
Using Eqs.~\eqref{compact_plus} and \eqref{compact_minus}
in Eq.~\eqref{conditional_AB}, we obtain
\begin{align}
 \bra{ij}\rho_{AB}^{+}\ket{kl}
 &=\frac{\sqrt{p_ip_jp_kp_l}}{P_+}C_{kl,ij}\nonumber\\
 &\quad\times B(v_{kl},v_{ij})[1-B(u_{kl},u_{ij})],
 \label{density_plus}\\
 \bra{ij}\rho_{AB}^{-}\ket{kl}
 &=\frac{\sqrt{p_ip_jp_kp_l}}{P_-}C_{kl,ij}\nonumber\\
 &\quad\times B(u_{kl},u_{ij})[1-B(v_{kl},v_{ij})].
 \label{density_minus}
\end{align}
where
\begin{equation}
	B(z,z')=(1-p_d)e^{-z^*z'},
\end{equation}
and
\begin{align}
	C_{ij,kl}
	&=\exp\bigg[
	-\frac{|\alpha_i|^2+|\alpha_j|^2
		+|\alpha_k|^2+|\alpha_l|^2}{2}\nonumber\\
	&\qquad+\alpha_i^*\alpha_k
	+\alpha_j^*\alpha_l
	\bigg].
\end{align}
Equations~\eqref{density_plus} and \eqref{density_minus}
determine the two $9\times9$ conditional matrices for given $\mu$, $\epsilon$, $q$, $\tau$, $\delta$, and $p_d$. For key generation from the destructive port, the eigenvalues of $\rho_{AB}^-$ and its dephased counterpart enter Eq.~\eqref{conditional_entropy_numerical}.

\subsection{Ideal loss-only scenario}

Consider fixed-phase encoding ($q=0$), perfect phase matching ($\delta=0$), and vanishing dark counts ($p_d=0$). The preparation probabilities reduce to
\begin{equation}
	p_0=1-\epsilon,\qquad
	p_1=\epsilon,\qquad
	p_2=0.
\end{equation}
Thus only four joint input configurations $(00,01,10,11)$
need be considered. We introduce
\begin{equation}
	x=\tau\mu,\qquad
	s=e^{-x/2}(1-e^{-x/2}).
\end{equation}

\subsubsection{Destructive-port announcement}

For the configuration $00$, both fields are in the vacuum state; for $11$, the two equal fields interfere destructively at $D_-$. Consequently, only the NS and SN configurations contribute to the destructive-port announcement in this scenario.\\
\indent Using Eq.~\eqref{compact_minus}, we find
\begin{align}
	\bra{\Psi_{01}}F^-\ket{\Psi_{01}}&=s,\\
	\bra{\Psi_{10}}F^-\ket{\Psi_{10}}&=s,\\
	\bra{\Psi_{01}}F^-\ket{\Psi_{10}}
	&=-e^{-\mu}(1-e^{-x/2}).
\end{align}
Introducing the normalized overlap magnitude
\begin{equation}
	c_-=e^{-\mu+x/2},
\end{equation}
and invoking Eq.~\eqref{announcement_probability}, we obtain
\begin{equation}
	P_-=2\epsilon(1-\epsilon)s.
\end{equation}
The conditional density operator in the supported basis $(01,10)$ then follows from Eq.~\eqref{conditional_AB}:
\begin{equation}
	\rho_{AB}^-=
	\frac{1}{2}
	\begin{pmatrix}
		1 & -c_-\\
		-c_- & 1
	\end{pmatrix}.
\end{equation}
Since the two basis states correspond to distinct raw-bit values of Alice, dephasing gives
\begin{equation}
	\mathcal{Z}(\rho_{AB}^-)
	=\frac{1}{2}
	\begin{pmatrix}
		1 & 0\\
		0 & 1
	\end{pmatrix}.
\end{equation}
The eigenvalues of $\rho_{AB}^-$ are $(1\pm c_-)/2$, whereas those of the dephased state are both $1/2$. Consequently,
\begin{align}
	S(\rho_{AB}^-)
	&=\hb\left(\frac{1-c_-}{2}\right),\\
	S(\mathcal{Z}(\rho_{AB}^-))&=1.
\end{align}
Substitution into Eq.~\eqref{entropy} yields
\begin{equation}
	H(K_A|E,-)
	=1-\hb\left(
	\frac{1-e^{-\mu+x/2}}{2}
	\right).
	\label{conditional_entropy_minus_ideal}
\end{equation}
Since $E_-=0$, the secret-key rate per signal-window pair is
\begin{align}
	R_-&=2\epsilon(1-\epsilon)e^{-x/2}
	(1-e^{-x/2})\nonumber\\
	&\quad\times
	\left[
	1-\hb\left(
	\frac{1-e^{-\mu+x/2}}{2}
	\right)
	\right].
	\label{SNS_rate_ideal}
\end{align}
For the destructive-port-only protocol, this constitutes the entire rate per signal-window pair. In the high-loss limit at fixed $\mu>0$, expansion in $\tau$ yields
\begin{equation}
 R_-=\epsilon(1-\epsilon)\tau\mu
 \left[1-\hb\left(\frac{1-e^{-\mu}}{2}\right)\right]+O(\tau^2).
\end{equation}
The factor $\epsilon(1-\epsilon)$ is maximized at
$\epsilon=1/2$, which is thus the optimum sending probability in this ideal fixed-phase scenario. The suppression of SS and NN configurations follows from the nominal effective measurement and is not assumed to hold under arbitrary attacks.

\section{Secret-key rate of PM-QKD}
\label{appendix_PM}

We derive the secret-key rate of the PM-MDI-QKD protocol
of Lin and L\"utkenhaus \cite{lin} using the conditional-state formalism employed for the proposed protocol.

\subsection{Source-replacement representation}

PM-QKD employs two equiprobable coherent states for key
generation,
\begin{equation}
	\ket{\psi_0}=\ket{\alpha},\qquad
	\ket{\psi_1}=\ket{-\alpha},
\end{equation}
where $\mu=|\alpha|^2$. Thus Alice's and Bob's auxiliary
systems are both two-dimensional. The source-replacement
state is
\begin{equation}
	\ket{\Phi_{\rm PM}}^{ABA'B'}
	=\frac{1}{2}\sum_{i,j=0}^{1}
	\ket{ij}^{AB}\ket{\Psi_{ij}}^{A'B'},
	\label{PM_source}
\end{equation}
where
\begin{equation}
	\ket{\Psi_{ij}}^{A'B'}
	=\ket{\psi_i}^{A'}\ket{\psi_j}^{B'}.
\end{equation}
In accordance with Eq.~\eqref{isometry}, the action of
the isometry on the joint optical state is
\begin{equation}
	U\ket{\Psi_{ij}}
	=\sum_{\kappa}
	\ket{\kappa}^{C}\ket{e_{ij}^{\kappa}}^{E},
\end{equation}
with
\begin{equation}
	\braket{e_{ij}^{\kappa}|e_{kl}^{\kappa}}
	=\bra{\Psi_{ij}}F^\kappa\ket{\Psi_{kl}}.
\end{equation}

\subsection{Conditional joint quantum state}

Conditioned on Charlie's announcement $\kappa$, the
joint state of Alice, Bob, and Eve is
\begin{equation}
	\ket{\Phi_{\rm PM}^{\kappa}}^{ABE}
	=\frac{1}{2\sqrt{P_\kappa}}
	\sum_{i,j=0}^{1}
	\ket{ij}^{AB}\ket{e_{ij}^{\kappa}}^{E},
\end{equation}
where
\begin{equation}
	P_\kappa=\frac{1}{4}\sum_{i,j=0}^{1}
	\bra{\Psi_{ij}}F^\kappa\ket{\Psi_{ij}}
\end{equation}
is the announcement probability, assumed nonzero. Tracing
out Eve and using the overlap relation yields
\begin{align}
	\rho_{AB}^{\prime\kappa}
	&=\frac{1}{4P_\kappa}
	\sum_{i,j,k,l=0}^{1}
	\bra{\Psi_{kl}}F^\kappa\ket{\Psi_{ij}}
	\ket{ij}\bra{kl}.
	\label{PM_conditional_AB}
\end{align}
Throughout this appendix, primed density operators refer
to the quantum states associated with PM-QKD. For numerical evaluation of this density operator, we
employ the same optical model and effective POVM as in
the proposed protocol, restricted to the PM-QKD alphabet.

\subsection{Raw-key assignment and error rate}

Alice and Bob encode their bits in the signs of the coherent amplitudes. Bob flips his bit upon the announcement $\kappa=-$. Consequently, for $\kappa=+$, configurations $(0,0)$ and $(1,1)$ yield equal raw bits, whereas $(0,1)$ and $(1,0)$ yield erroneous bits. The reverse holds for $\kappa=-$. The conditional bit-error probabilities are
\begin{align}
 E_+&=\bra{01}\rho_{AB}^{\prime +}\ket{01}+\bra{10}\rho_{AB}^{\prime +}\ket{10},\\
 E_-&=\bra{00}\rho_{AB}^{\prime -}\ket{00}+\bra{11}\rho_{AB}^{\prime -}\ket{11}.
\end{align}

\subsection{Evaluation of the Holevo information}

Let $M_a^A=\ket a\bra a$ and $Q_a=M_a^A\otimes I^B$.
The conditional raw-bit probability and projected density
operator are
\begin{align}
 w_a^\kappa&=\Tr(Q_a\rho_{AB}^{\prime\kappa}),\\
\rho_{AB|a}^{\prime\kappa}&=Q_a\rho_{AB}^{\prime\kappa}Q_a/w_a^\kappa
\end{align}
for $w_a^\kappa>0$. By purity of the composite system $ABE$ and of its normalized projection onto Alice's raw-bit subspace,
\begin{align}
 \chi_{\rm PM}^\kappa&=S(\rho_{AB}^{\prime\kappa})-\sum_{a=0}^1 w_a^\kappa S(\rho_{AB|a}^{\prime\kappa}).
 \label{PM_Holevo}
\end{align}
where zero-probability terms are omitted. The conditional
entropy is therefore
\begin{equation}
	H(K_A|E,\kappa)
	=\hb(w_0^\kappa)-\chi_{\rm PM}^{\kappa}.
\end{equation}

\subsection{Secret-key rate}

Since both conclusive announcement classes are processed
separately, the asymptotic secret-key rate of PM-QKD per
signal-window pair is
\begin{align}
	R_{\rm PM}
	&=\sum_{\kappa\in\{+,-\}}P_\kappa\times
	\max\big\{0,\hb(w_0^\kappa)
	-\chi_{\rm PM}^{\kappa}\nonumber\\
	&\hspace{3.5cm}
	-f_{\rm EC}\hb(E_\kappa)\big\}.
	\label{PM_rate_general}
\end{align}
By the symmetries of the nominal optical model,
\begin{align}
	P_+&=P_-,\\
	E_+&=E_-\equiv E_{\rm PM},\\
	\chi_{\rm PM}^{+}
	&=\chi_{\rm PM}^{-}\equiv\chi_{\rm PM},\\
	w_0^\kappa&=w_1^\kappa=\frac{1}{2}.
\end{align}
Thus the two port gains, bit-error probabilities, and Holevo quantities coincide, and Alice's raw bit is equiprobable for either exclusive-click announcement.\\
\indent With $x=\tau\mu$, the correct and erroneous exclusive-click probabilities are
\begin{align}
	Q_c&=(1-p_d)e^{-x(1-\cos\delta)}
	\nonumber\\
	&\quad\times
	[1-(1-p_d)e^{-x(1+\cos\delta)}],\\
	Q_e&=(1-p_d)e^{-x(1+\cos\delta)}
	\nonumber\\
	&\quad\times
	[1-(1-p_d)e^{-x(1-\cos\delta)}].
\end{align}
Taking into account the four equiprobable input configurations,
\begin{equation}
	P_+=P_-=\frac{Q_c+Q_e}{2},
\end{equation}
and
\begin{equation}
	E_{\rm PM}=\frac{Q_e}{Q_c+Q_e}.
\end{equation}
Since $\hb(1/2)=1$, Eq.~\eqref{PM_rate_general} reduces to
\begin{equation}
	R_{\rm PM}=(Q_c+Q_e)\times
	\max\left\{0,1-\chi_{\rm PM}
	-f_{\rm EC}\hb(E_{\rm PM})\right\},
	\label{PM_rate}
\end{equation}
where $\chi_{\rm PM}$ is evaluated via Eq.~\eqref{PM_Holevo}. \\

\subsection{Ideal loss-only scenario}

For $\delta=0$ and $p_d=0$, the above probabilities reduce to
\begin{equation}
	Q_c=1-e^{-2x},\qquad Q_e=0.
\end{equation}
For the constructive-port announcement, only configurations $(0,0)$ and $(1,1)$ contribute. Their effective measurement matrix elements are
\begin{align}
	\bra{\Psi_{00}}F^+\ket{\Psi_{00}}
	&=1-e^{-2x},\\
	\bra{\Psi_{11}}F^+\ket{\Psi_{11}}
	&=1-e^{-2x},\\
	\bra{\Psi_{00}}F^+\ket{\Psi_{11}}
	&=e^{-4\mu}(1-e^{2x}).
\end{align}
Let $\ket{\Theta_{ij}^\kappa}$ denote Eve's normalized
conditional state for input $(i,j)$ and announcement $\kappa$:
\begin{equation}
	\ket{\Theta_{ij}^{\kappa}}
	=
	\frac{\ket{e_{ij}^{\kappa}}}
	{\sqrt{\bra{\Psi_{ij}}F^\kappa
			\ket{\Psi_{ij}}}},
	\label{PM_normalized_Eve}
\end{equation}
provided $P(\kappa|i,j)>0$. The overlap of two such states is
\begin{equation}
	\braket{\Theta_{ij}^{\kappa}|
		\Theta_{kl}^{\kappa}}
	=
	\frac{\bra{\Psi_{ij}}F^\kappa\ket{\Psi_{kl}}}
	{\sqrt{
			\bra{\Psi_{ij}}F^\kappa\ket{\Psi_{ij}}
			\bra{\Psi_{kl}}F^\kappa\ket{\Psi_{kl}}
	}}.
	\label{PM_normalized_overlap}
\end{equation}
Hence the magnitude of the conditional overlap is
\begin{align}
	\left|\braket{\Theta_{00}^{+}
		|\Theta_{11}^{+}}\right|
	&=\frac{e^{-4\mu}(e^{2x}-1)}
	{1-e^{-2x}}=e^{-4\mu+2x}.
\end{align}
\indent Since the two accepted configurations are equiprobable, the nonzero eigenvalues of the conditional density operator are
\begin{equation}
	\lambda_{\pm}
	=\frac{1\pm e^{-4\mu+2x}}{2}.
\end{equation}
Eve's states conditioned on the individual raw-bit outcomes of Alice are pure, and hence their entropies vanish. Equation~\eqref{PM_Holevo} therefore reduces to
\begin{equation}
	\chi_{\rm PM}
	=\hb\left(\frac{1-e^{-4\mu+2x}}{2}\right).
\end{equation}
The same result is obtained for the destructive-port announcement. Substituting into Eq.~\eqref{PM_rate}, we obtain
\begin{equation}
	R_{\rm PM}=(1-e^{-2x})
	\left[
	1-\hb\left(\frac{1-e^{-4\mu+2x}}{2}\right)
	\right].
	\label{PM_rate_ideal}
\end{equation}
For $\eta_d=1$, Eq.~\eqref{PM_rate_ideal} recovers
Eq.~(24) of Ref.~\cite{lin}, confirming the consistency
of the conditional-state formalism in the loss-only case.\\
\indent In the high-loss limit ($\tau\to0$), expansion of
Eq.~\eqref{PM_rate_ideal} yields
\begin{equation}
	R_{\rm PM}
	=2\tau\mu
	\left[
	1-\hb\left(\frac{1-e^{-4\mu}}{2}\right)
	\right]
	+O(\tau^2).
	\label{PM_rate_high_loss}
\end{equation}

\bibliographystyle{apsrev4-2}
\bibliography{references}
\end{document}